# Projection-Domain Gradient Consistency for Phantom-Free CBCT Self-Calibration

Zhisheng Wang, Xiaoyu Liu, Kang Wang, Wenfeng Xu, Lingfeng Wu, Yan Xiong, and Bo Ao

**Abstract—Projection lateral truncation is common in practical cone-beam computed tomography (CBCT) because a finite detector width, high magnification, and large or off-centered objects can place part of the object outside the detector. The resulting loss of support weakens the projection redundancy available for phantom-free geometry calibration. We estimate horizontal detector offset and detector in-plane rotation by maximizing normalized gradient information (NGI) between measured projections and digitally reconstructed radiographs in the three-dimensional domain. Sensitivity analysis identifies horizontal detector offset and in-plane rotation as the two dominant parameters, which are optimized using a two-stage covariance-adaptive Gaussian search. A fixed half-cosine taper is applied only to the Feldkamp–Davis–Kress (FDK) input, while NGI is evaluated on the original measured projections. In basic simulations, the proposed method achieves mean absolute errors of 0.027 px and 0.122°, reduces the mean reconstruction root mean square error (RMSE) from 0.256 to 0.055, and increases the mean structural similarity index measure (SSIM) from 0.289 to 0.381. Experiments with additional geometric errors further delineate the applicability of the reduced parameter model. On nontruncated data, calibration suppresses geometric artifacts while preserving fine boundaries and other high-frequency details. Under lateral truncation, the proposed method provides more stable horizontal-offset estimates than Grangeat epipolar consistency condition-based method. Truncated real experiments further show consistent estimates across subsets and clearer preservation of component boundaries. Overall, the proposed method enables accurate, detail-preserving, and phantom-free CBCT self-calibration across both complete and laterally truncated acquisitions.**

**Index Terms—Cone-beam computed tomography, evolutionary optimization, geometric self-calibration, normalized gradient information, truncated projections.**

## I. INTRODUCTION

Cone-beam computed tomography (CBCT) is a three-dimensional (3D) imaging technique widely used in medical imaging [1–3] and industrial nondestructive testing [4–6] because it provides fast acquisition, a large field of view, and high spatial resolution. In practical CBCT, finite detector width, high geometric magnification, and large or off-centered objects often place part of the object outside the detector and cause lateral truncation. This incomplete support is especially relevant to scan-integrated calibration because the same projections must support both geometry estimation and reconstruction. CBCT reconstruction also depends strongly on the system geometry. Manufacturing tolerances, installation and alignment errors, mechanical wear, and vibration can shift the actual geometry from its nominal values, producing edge blur and geometric distortion. Existing corrections can be broadly classified as offline and online calibration methods [7].

Offline calibration methods generally rely on high-precision phantoms: the system parameters are estimated from a scan of an object whose geometry is known in advance. Noo et al. [8] derived geometric parameters analytically from the elliptical projection trajectories of two spheres. Yang et al. [9] used 12 steel beads on two planes to calibrate each view of a nonideal circular trajectory. Li et al. [10] combined a parametric trajectory model with nonlinear optimization, and Butzhammer et al. [11] later obtained six-degree-of-freedom calibration from a single sphere. Abella et al. [12] quantified tolerable errors in individual geometric parameters, while Pivot et al. [13] estimated C-arm geometry without prior knowledge of the marker layout. These approaches are accurate and stable, but they require a dedicated object and acquisition and are therefore less suitable for scan-integrated calibration.

Phantom-free calibration methods avoid dedicated calibration scans but differ in computational cost and data requirements. Image-quality objectives repeatedly reconstruct a volume and are therefore expensive [14–16]. Projection-domain consistency methods exploit redundant measurements more directly. Panetta et al. [17] used fan-beam redundancy, and Luo et al. [18] formulated a Grangeat epipolar consistency condition (G-ECC) for microscopic CBCT. G-ECC is effective when the required Radon-plane data are sufficiently measured, but lateral truncation can bias those plane integrals and destabilize the estimated geometry. Registration-based methods compare measured projections with digitally reconstructed radiographs (DRRs) [19,20], while recent work extends calibration to helical or arbitrary trajectories [21–23]. Learning-based correction offers fast inference [24,25] but introduces training-distribution and interpretability constraints.

To address these limitations, we propose a phantom-free CBCT self-calibration method that jointly estimates the horizontal detector offset $\Delta u$ and detector in-plane rotation $\Delta\theta_w$ without a calibration phantom or prior volume. Unlike G-ECC, which differentiates Radon-plane integrals, and the reference-volume method of Ouadah et al. [20], the proposed loop uses only the acquired projections and a two-parameter global geometry. Normalized gradient information (NGI) is evaluated

(Corresponding author: Bo Ao.) The authors are with the Key Laboratory of Nondestructive Testing (Ministry of Education), Nanchang Hangkong University, Nanchang 330063, China, and also with the Intelligent Non-Destructive Testing Innovation Center of Taihang Laboratory, Nanchang Hangkong University, Nanchang 330096, China (e-mail: zhishengwang6@163.com, aobo0328@nchu.edu.cn).

in $(u, v, \beta)$, so detector-plane structure and its evolution over view angle enter one objective. Sensitivity analysis defines the two-parameter operating model, and a two-stage covariance-adaptive Gaussian search performs the optimization. The main contributions are: 1) a phantom-free reconstruction–forward-projection loop with no prior volume; 2) a three-dimensional NGI objective for joint offset and rotation estimation; and 3) paired evaluation against standard Luo-type G-ECC using centered-object simulations, physically displaced-object simulations, and measured truncated printed-circuit-board (PCB) projections. The calibration loop applies a fixed detector-edge taper only to the projection copy entering Feldkamp–Davis–Kress (FDK) reconstruction [26], while NGI retains the original measured projections as its reference.

The remainder of this paper is organized as follows. Section II defines the geometric model, projection-domain NGI, and the implemented covariance-adaptive search. Section III evaluates two-parameter accuracy, sensitivity to omitted errors, alternative objectives, the G-ECC baseline, and practical datasets. Section IV interprets the evidence and its limits, and Section V concludes the paper.

# II. ALGORITHM

## *A. Model and Analysis*

### *1) CBCT Geometric Parameters*

A CBCT system is described by the X-ray source, center of rotation, and flat-panel detector. Seven error parameters are considered (Fig. 1): detector translations $\Delta u$ and $\Delta v$; detector rotations $\Delta\theta_u$, $\Delta\theta_v$, and $\Delta\theta_w$, where $\Delta\theta_w$ is the in-plane rotation about the detector normal; and deviations $\Delta SOD$ and $\Delta SDD$ in the source-to-object distance (*SOD*) and source-to-detector distance (*SDD*), respectively.

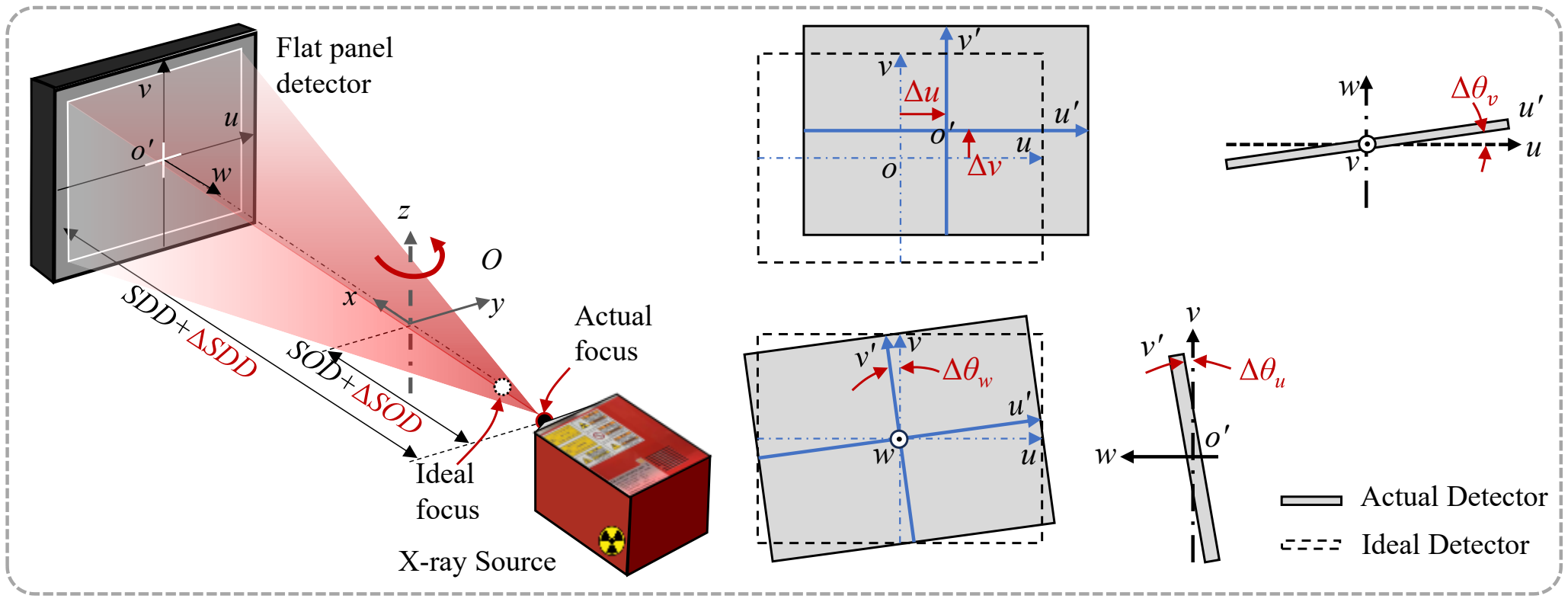

Fig. 1. Geometric parameters of the CBCT system.

### *2) Sensitivity Analysis*

To identify the geometric errors that most affect reconstruction, we evaluated seven parameters in two experiments. The first varied each parameter at five levels, giving 35 cases. The levels were {1, 2.5, 5, 7.5, 10} px for $\Delta u$ and $\Delta v$, and {1, 2, 3, 4, 5} for rotations and distance errors, expressed in degrees and millimetres, respectively. The second evaluated seven representative single-error cases and all 21 pairs, giving 28 cases. Figure 2 shows the root mean square error (RMSE) relative to the error-free reference, which measures image degradation. $\Delta u$ gives the steepest response, reaching 0.1993, and every pair containing $\Delta u$ lies in the highest RMSE range (0.198–0.213). Thus, we select $\Delta u$ first.

Fig. 2(c) evaluates whether a second error adds distortion beyond $\Delta u$ by subtracting the $\Delta u$-only RMSE from the paired-case RMSE. A positive value means additional degradation. Fig. 2(d) divides the paired-case RMSE by the sum of the two single-error RMSEs. Under this definition, a ratio near 1 means nearly additive effects and weak overlap; a lower ratio means stronger overlap. $\Delta SDD$ gives the largest marginal increase (0.0136), but it mainly changes magnification and is difficult to distinguish from other scale effects. Among the detector-pose errors, $\Delta\theta_w$ has a positive marginal increase (0.0018) and the highest ratio with $\Delta u$ (0.922). Its distortion is therefore distinct from the $\Delta u$ effect, so we select $\Delta\theta_w$ second. The selection reduces search cost, but remains empirical and does not prove global identifiability.

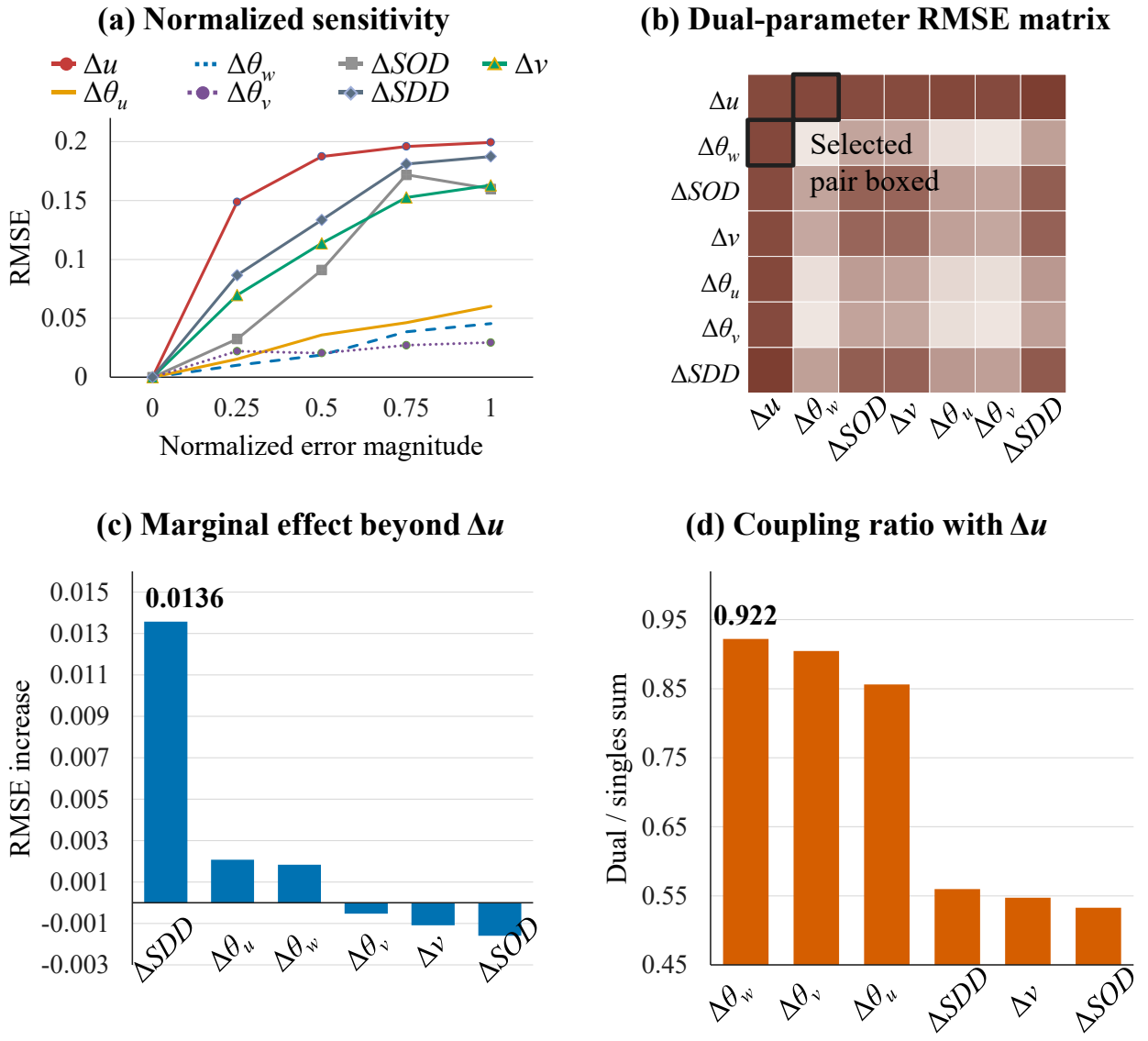

Fig. 2. Sensitivity analysis and selection of the target parameters. (a) Normalized single-parameter RMSE curves. (b) Dual-parameter RMSE matrix. (c) Marginal RMSE beyond $\Delta u$. (d) Coupling ratio with $\Delta u$.

## *B. Principle of Geometric Self-Calibration*

The calibration forms a reconstruction–forward-projection loop. For each candidate $(\Delta u, \Delta\theta_w)$, *ApplyCorrection* updates only the detector-$u$ offset and in-plane detector rotation in the nominal geometry; all other geometric parameters remain fixed. *FDKRecon* denotes Ram–Lak-filtered Feldkamp–Davis–Kress (FDK) on the specified grid, and *ForwardProject* generates DRRs on the measured detector grid and at the measured view angles using the same candidate geometry. *NGI* compares these DRRs with the measured projections, and the resulting fitness updates the two-stage covariance-adaptive search.

### *1) Projection Consistency*

A candidate geometry affects both the reconstructed volume and its forward projections. With an incorrect geometry, reconstructed structures are displaced or distorted, and their DRRs disagree with the measured projections. In ideal noise-free data, the correct geometry must satisfy the consistency condition:

$$\boldsymbol{G} = \boldsymbol{G}_{\text{true}} \Rightarrow \begin{cases} f_{\boldsymbol{G}}(x,y,z) = f_{\boldsymbol{G}_{\text{true}}}(x,y,z) \\ D_{\boldsymbol{G}}(\beta,u,v) = P(\beta,u,v) \end{cases}, \tag{1}$$

where $\boldsymbol{G}_{\text{true}}$ is the true geometry and $\boldsymbol{G}$ is a candidate geometry; $f$ and $f_{\boldsymbol{G}}$ are the true and reconstructed attenuation volumes; and $D_{\boldsymbol{G}}(\beta, u, v)$ and $P(\beta, u, v)$ are the DRR and measured projection. Equation (1) is a necessary ideal condition, not a uniqueness theorem: finite sampling, noise, limited object structure, and an incomplete geometric model can make distinct candidates produce similar projections. Calibration therefore searches for the candidate that maximizes the observable agreement between $D_{\boldsymbol{G}}$ and $P$.

### *2) NGI Similarity Metric*

Following the gradient-information construction in [20], we define a projection-domain $NGI$ score from gradient-direction agreement and the magnitude shared by the two projection sets. The present form extends the gradient vector from $(u, v)$ to $(u, v, \beta)$ and uses the fixed-image gradient energy in (2) as a candidate-independent normalization. It therefore emphasizes structural alignment while reducing sensitivity to global intensity differences between measured and reprojected data. The DRR is treated as the moving image $I_m(\boldsymbol{x})$, $\boldsymbol{x} = (\beta, u, v)$, and the measured projection is the fixed image $I_f(\boldsymbol{x})$ ; their similarity is defined by (2). Gradients are evaluated at each detector coordinate and view angle so that both spatial and angular changes contribute to the objective.

$$NGI = \frac{GI}{\sum_{\boldsymbol{x}} |\nabla I_f(\boldsymbol{x})|^2 + \varepsilon}. \tag{2}$$

Here, $\varepsilon$ is a small quantity added to prevent division by zero; $GI$ represents the gradient information and it defined in (7). Equations (3)–(5) compute $\nabla I_f$, $\nabla I_m$, and their magnitudes in the projection domain $(u, v, \beta)$. The $u$- and $v$-components describe detector-plane edge alignment. The $\beta$-component describes how those structures evolve between views and therefore adds sensitivity to detector in-plane rotation.

$$\nabla I_f = \left(\frac{\partial I_f}{\partial u}, \frac{\partial I_f}{\partial v}, \frac{\partial I_f}{\partial \beta}\right), \nabla I_m = \left(\frac{\partial I_m}{\partial u}, \frac{\partial I_m}{\partial v}, \frac{\partial I_m}{\partial \beta}\right), \tag{3}$$

$$|\nabla I_f| = \sqrt{\left(\frac{\partial I_f}{\partial u}\right)^2 + \left(\frac{\partial I_f}{\partial v}\right)^2 + \left(\frac{\partial I_f}{\partial \beta}\right)^2}, \tag{4}$$

$$|\nabla I_{\boldsymbol{m}}| = \sqrt{\left(\frac{\partial I_m}{\partial u}\right)^2 + \left(\frac{\partial I_m}{\partial v}\right)^2 + \left(\frac{\partial I_m}{\partial \beta}\right)^2}. \tag{5}$$

Each candidate FDK uses a projection copy tapered at both detector-$u$ boundaries to reduce the ramp-filter response to an abrupt cutoff. Let $d(u) = \min[u + 0.5, N_u - u - 0.5]$. The weight is $0.5[1 - \cos(\pi d(u)/T)]$ for $d(u) < T$ and one otherwise; $T$ is fixed at 30 detector columns. The original measured line integrals remain the NGI fixed image. This is apodization, not completion or extrapolation, and cannot recover missing attenuation.

For numerical evaluation, all three derivatives use centered first differences on the sampled projection array, $[I(\mathrm{i} + 1) - I(\mathrm{i} - 1)]/2$. Detector columns, detector rows, and views are treated in sample-index units. The outermost sample on each axis is excluded, the angular axis is not wrapped across the first and last view, and $\varepsilon = 10^{-8}$. The measured line-integral projections and DRRs are evaluated on the same array without an additional spatial mask or NGI-domain smoothing. Consequently, candidate scores are comparable within one acquisition, but absolute *NGI* values are not compared across datasets with different detector pitch, binning, or angular sampling.

The following equation maps the normalized gradient dot product to a directional weight in [0, 1]. Consequently, locations with aligned gradients contribute strongly, whereas conflicting gradient directions are suppressed.

$$w = \frac{1}{2}\left(\frac{\nabla I_f \cdot \nabla I_m}{|\nabla I_f| \cdot |\nabla I_m| + \varepsilon} + 1\right). \tag{6}$$

Here, the directional weight equals 1 for aligned gradients and 0 for opposite gradients. Equation (7) multiplies this agreement by the smaller gradient magnitude, so an edge found in only one projection set cannot dominate the score. The fixed-image gradient energy normalizes the score within a dataset; because it is constant across candidates, it changes scale but not candidate ranking.

$$GI = \sum_{\boldsymbol{x}} w(\boldsymbol{x}) \cdot \min\left(|\nabla I_f(\boldsymbol{x})|, |\nabla I_m(\boldsymbol{x})|\right) \tag{7}$$

The objective therefore rewards edges that agree in position, direction, and view-to-view evolution. Let $D(\Delta u, \Delta\theta_w)$ denote the candidate DRR set generated on the measured detector grid. Calibration maximizes *NGI* over $\Delta u$ and $\Delta\theta_w$, as stated in (8).

$$\max_{\Delta u, \Delta\theta_w} NGI(P, D(\Delta u, \Delta\theta_w)) \tag{8}$$

Algorithm 1 defines *FitnessEval*, the fitness function called by Algorithm 2. *TaperU* is the detector-edge apodization, and *Gradient3D* uses the centered differences specified in this section. The angle $\gamma$ is formed by the projection-domain gradients $\nabla \boldsymbol{P}$ and $\nabla \boldsymbol{D}$.

## *C. Optimization Algorithm*

The objective includes reconstruction, forward projection, interpolation, filtering, and gradient evaluation, so no analytic derivative with respect to geometry is used. We employ a problem-specific two-stage covariance-adaptive Gaussian search derived from the covariance matrix adaptation evolution strategy (CMA-ES) [27]. Unlike canonical CMA-ES, the implemented search omits evolution paths and a separate global step-size update. Equations (9)–(12) and Algorithm 2 therefore define the complete update used in this study; we refer to it below by the descriptive term covariance-adaptive Gaussian search.

At generation $g$, the search samples $\lambda$ candidates from the normal distribution $N(\boldsymbol{m}, \boldsymbol{C})$ in (9), where $\boldsymbol{m}$ is the search center and $\boldsymbol{C}$ controls scale and correlation. The current-generation maximizer replaces $\boldsymbol{m}$ through (10), and the fitness-weighted scatter about that center replaces $\boldsymbol{C}$ through (11).

$$\boldsymbol{x}_k{}^{(g+1)} \sim N\left(\boldsymbol{m}^{(g)}, \boldsymbol{C}^{(g)}\right), k = 1, \ldots, \lambda, \tag{9}$$

where $g$ is the generation index and $\lambda$ is the population size. The best candidate updates the search center through (10).

$$\boldsymbol{m}^{(g+1)} = \boldsymbol{x}_{\text{best}}{}^{(g+1)}. \tag{10}$$

Here, $\boldsymbol{x}_{\text{best}}$ is the maximizer in the current generation, and $f_{\text{best}}$ is its fitness.

Algorithm 1 NGI-Based Fitness Evaluation

**Input:** Candidate $\boldsymbol{\theta} = (\Delta u, \Delta\theta_w)$; measured projections $\{P_i\}$; nominal geometry $\boldsymbol{G}_0$; reconstruction grid $\boldsymbol{V}$; fixed detector-edge taper width $T$.

**Output:** NGI similarity score $f(\boldsymbol{\theta})$.

$\boldsymbol{G}_{\boldsymbol{\theta}} \leftarrow \textit{ApplyCorrection}(\boldsymbol{G}_0, \Delta u, \Delta\theta_w)$<br>
$\{P^{\text{tap}}{}_i\} \leftarrow \textit{TaperU}(\{P_i\}, T)$<br>
$I_{\boldsymbol{\theta}} \leftarrow \textit{FDKRecon}(\{P^{\text{tap}}{}_i\}, \boldsymbol{G}_{\boldsymbol{\theta}}, \boldsymbol{V})$ — low-resolution *R*–L-filtered FDK<br>
$\{D_i\} \leftarrow \textit{ForwardProject}(I_{\boldsymbol{\theta}}, \boldsymbol{G}_{\boldsymbol{\theta}})$<br>
$\nabla\boldsymbol{P} \leftarrow \textit{Gradient3D}(\{P_i\})$; $\nabla\boldsymbol{D} \leftarrow \textit{Gradient3D}(\{D_i\})$<br>
Compute $|\nabla\boldsymbol{P}|$ and $|\nabla\boldsymbol{D}|$ from their $u$-, $v$-, and $\beta$-components<br>
$\cos\gamma \leftarrow (\nabla\boldsymbol{P} \cdot \nabla\boldsymbol{D})/(|\nabla\boldsymbol{P}|\,|\nabla\boldsymbol{D}| + \varepsilon)$<br>
$w \leftarrow 0.5(\cos\gamma + 1) \in [0, 1]$<br>
$GI \leftarrow \Sigma_{\boldsymbol{x}}\, w(\boldsymbol{x}) \min(|\nabla\boldsymbol{P}(\boldsymbol{x})|, |\nabla\boldsymbol{D}(\boldsymbol{x})|)$<br>
$NGI \leftarrow GI/(\Sigma_{\boldsymbol{x}}\, |\nabla\boldsymbol{P}(\boldsymbol{x})|^2 + \varepsilon)$<br>
return $NGI$

Note: *TaperU* modifies only the FDK copy; raw $\{P_i\}$ remains the NGI reference.

Algorithm 2 Two-Stage Covariance-Adaptive Gaussian Search for Geometric Self-Calibration

**Input:** Measured projections $\{P_i\}$; nominal geometry $\boldsymbol{G}_0$; fixed detector-edge taper width $T$;<br>
search range $R = \{\Delta u \in [-40, 40]\text{ px}, \Delta\theta_w \in [-4°, 4°]\}$;<br>
grids $\boldsymbol{V}_{\text{low}} = 512 \times 512 \times 32$ and $\boldsymbol{V}_{\text{full}} = 512^3$.

**Output:** Corrected parameters $\boldsymbol{\theta}^* = (\Delta u^*, \Delta\theta_w{}^*)$; reconstruction $I^*$.

**Stage 1: Coarse search**

$\boldsymbol{m} \leftarrow [0, 0]$; $\boldsymbol{C} \leftarrow \text{diag}([2\text{ px}, 1°])^2$; $\lambda \leftarrow 20$; $T_{\max} \leftarrow 10$<br>
for $t = 1$ to $T_{\max}$ do<br>
$\quad$ for $k = 1$ to $\lambda$ do<br>
$\quad\quad$ $\boldsymbol{\theta}_k \leftarrow N(\boldsymbol{m}, \boldsymbol{C})$; $\boldsymbol{\theta}_k \leftarrow \textit{Clip}(\boldsymbol{\theta}_k, R)$<br>
$\quad\quad$ $f_k \leftarrow \textit{FitnessEval}(\boldsymbol{\theta}_k, \{P_i\}, \boldsymbol{G}_0, \boldsymbol{V}_{\text{low}})$ — Algorithm 1<br>
$\quad$ end for<br>
$\quad$ $\boldsymbol{x}_{\text{best}} \leftarrow \arg\max_k f_k$; $f_{\text{best}} \leftarrow \max_k f_k$<br>
$\quad$ $\boldsymbol{m} \leftarrow \boldsymbol{x}_{\text{best}}$ — mean update, (10)<br>
$\quad$ $\boldsymbol{C} \leftarrow \Sigma_k\, w_k(\boldsymbol{\theta}_k - \boldsymbol{m})(\boldsymbol{\theta}_k - \boldsymbol{m})^T + \varepsilon\boldsymbol{I}_2$ — (11)<br>
end for<br>
$\boldsymbol{\theta}_{\text{coarse}} \leftarrow \boldsymbol{m}$

**Stage 2: Fine search**

$\boldsymbol{m} \leftarrow \boldsymbol{\theta}_{\text{coarse}}$; $\boldsymbol{C} \leftarrow \text{diag}([2\text{ px}, 1°])^2$; $\lambda \leftarrow 10$; $T_{\max} \leftarrow 15$<br>
for $t = 1$ to $T_{\max}$ do<br>
$\quad$ for $k = 1$ to $\lambda$ do<br>
$\quad\quad$ $\boldsymbol{\theta}_k \leftarrow N(\boldsymbol{m}, \boldsymbol{C})$; $\boldsymbol{\theta}_k \leftarrow \textit{Clip}(\boldsymbol{\theta}_k, R)$<br>
$\quad\quad$ $f_k \leftarrow \textit{FitnessEval}(\boldsymbol{\theta}_k, \{P_i\}, \boldsymbol{G}_0, \boldsymbol{V}_{\text{low}})$<br>
$\quad$ end for<br>
$\quad$ $\boldsymbol{x}_{\text{best}} \leftarrow \arg\max_k f_k$; $f_{\text{best}} \leftarrow \max_k f_k$<br>
$\quad$ $\boldsymbol{m} \leftarrow \boldsymbol{x}_{\text{best}}$<br>
$\quad$ $\boldsymbol{C} \leftarrow \Sigma_k\, w_k(\boldsymbol{\theta}_k - \boldsymbol{m})(\boldsymbol{\theta}_k - \boldsymbol{m})^T + \varepsilon\boldsymbol{I}_2$<br>
$\quad$ if $t > 10$ and $\textit{Converged}(f_{\text{best}}, t - 4{:}t)$ then break<br>
end for<br>
$\boldsymbol{\theta}^* \leftarrow \boldsymbol{m}$

**Full-resolution reconstruction**

$\boldsymbol{G}^* \leftarrow \textit{ApplyCorrection}(\boldsymbol{G}_0, \boldsymbol{\theta}^*)$; $I^* \leftarrow \textit{FDKRecon}(\{P_i\}, \boldsymbol{G}^*, \boldsymbol{V}_{\text{full}})$<br>
return $\boldsymbol{\theta}^*, I^*$

Note: $w_k$ is given by (12), with $f_{\max} = \max_j f_j$ in the current generation. Algorithm 1 uses the fixed $T$ for every candidate.

The exponential weights in (12) favor candidates near the generation maximum. In (11), $\varepsilon\boldsymbol{I}_2$ prevents singular covariance; $\boldsymbol{I}_2$ denotes the $2 \times 2$ identity matrix. The five-value sequence passed to *Converged* contains consecutive generation-best fitness values. Thus, the sampling, current-generation mean update, and weighted-covariance update are fully specified by (9)–(12) and Algorithm 2.

$$\begin{aligned} \boldsymbol{C}^{(g+1)} &= \sum_{k=1}^{\lambda} w_k\, y_k y_k^T + \varepsilon\boldsymbol{I}_2 \\ y_k &= \boldsymbol{x}_k^{(g+1)} - \boldsymbol{m}^{(g+1)}, \end{aligned} \tag{11}$$

$$w_k = \frac{\exp[2(f_k - f_{\max})]}{\sum_j \exp[2(f_j - f_{\max})]}, \tag{12}$$

where $w_k$ is the fitness-based weight, $f_k$ is candidate $k$'s fitness, $f_{\max}$ is the generation maximum, and $\varepsilon$ regularizes $\boldsymbol{C}$.

The first stage uses $\boldsymbol{V}_{\text{low}}$, the admissible range $R$, $\lambda = 20$, and ten generations. The second stage restarts at the coarse estimate with $\lambda = 10$ and at most 15 generations, using the same $\boldsymbol{V}_{\text{low}}$ grid and stated initial covariance. *Clip* denotes componentwise projection of a sampled candidate onto the search range $R$. In the fine stage, *Converged* is true after generation 10 when both the absolute change across the five most recent best-fitness values is below $10^{-5}$ and their standard deviation is below $10^{-4}$; otherwise the search continues to generation 15. Only the final reconstruction uses $\boldsymbol{V}_{\text{full}}$. The two stages therefore differ in initialization, population, and iteration budget, not reconstruction resolution.

Algorithm 2 gives the exact implemented update, and Fig. 3 shows the corresponding workflow. The CMA-ES family label retained in the workflow indicates the origin of the search; Algorithm 2, including its stated covariance and stopping rule, defines the implemented variant.

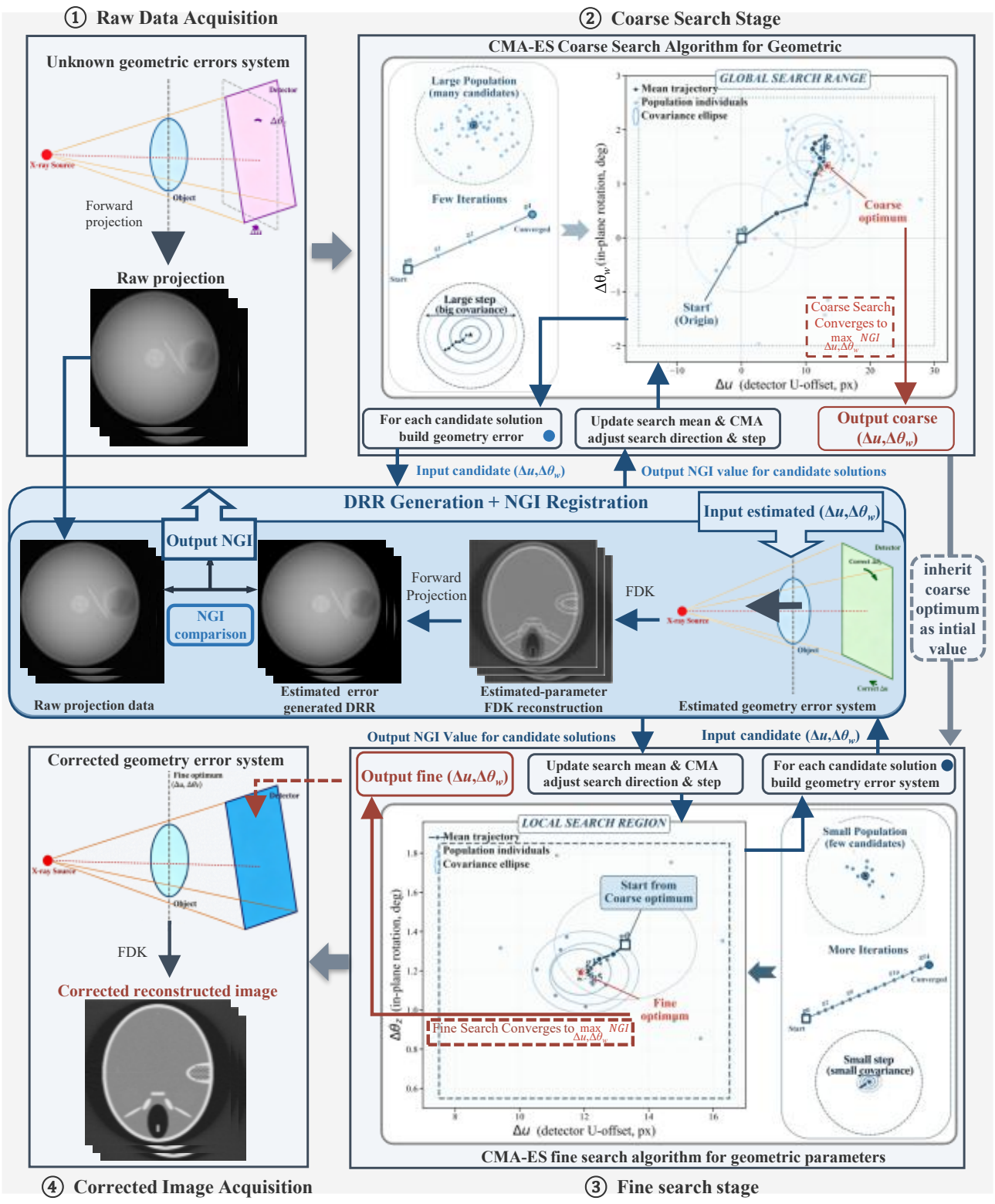

Fig. 3. Overall flowchart of the proposed geometric self-calibration method.

# III. EXPERIMENTS

Experiments first assess two-parameter accuracy, robustness to omitted errors, and sensitivity to the objective function. They then compare the proposed method with standard G-ECC for centered and physically displaced objects, followed by practical scans without geometric ground truth. The displaced-object simulations reproduce view-dependent lateral truncation without post-acquisition cropping. Simulation RMSE and structural similarity (SSIM) are computed against the error-free reference. Unless stated otherwise, each simulation uses one fixed Poisson realization and one optimizer run; reported case means summarize predefined geometries rather than repeated stochastic trials.

## *A. Basic Performance*

### *1) Experimental Setup*

Basic tests use FDK reconstruction with a Ram–Lak ($R$–L) filter and the FORBILD 3D phantom. The phantom contains high-contrast boundaries and lower-contrast internal structures, making residual displacement, rotational distortion, and blur visible at different spatial scales. Table I lists the geometry.

TABLE I

GEOMETRIC PARAMETERS OF THE SIMULATED SCANNING SYSTEM

| Parameter | Value | Parameter | Value |
| --- | --- | --- | --- |
| *SOD* | 60 mm | Number of projection views | 360 |
| *SDD* | 800 mm | Scan angular range | 0–360° |
| Detector pixel size | 0.4 mm | Reconstruction voxel size | 0.0150 mm |
| Detector array size | 256 × 256 px | Reconstruction matrix | 512 × 512 × 512 vx |

Nine cases use ground-truth parameter pairs drawn from $\Delta u \in \{0, 5, 10\}$ px and $\Delta\theta_w \in \{0°, 1°, 2°\}$. G0 is error-free, G1–G4 contain one nonzero parameter, and G5–G8 contain both. The calibration estimates the same two geometry parameters; for each parameter, the signed estimation error is the estimated value minus its imposed ground-truth value. The incident photon number is $I_0 = 5 \times 10^4$ per detector element. The coarse and fine search settings are defined in Algorithm 2; the fine stage is initialized from the coarse estimate.

### *2) Results and Analysis*

Fig. 4 compares G0–G8. Rotational distortion appears in G1–G2, displacement or double contours in G3–G4, and both effects in G5–G8. Calibration restores the main contours in every nonzero-error case, with slight residual blur at the largest $\Delta u$ values (G4, G7, and G8).

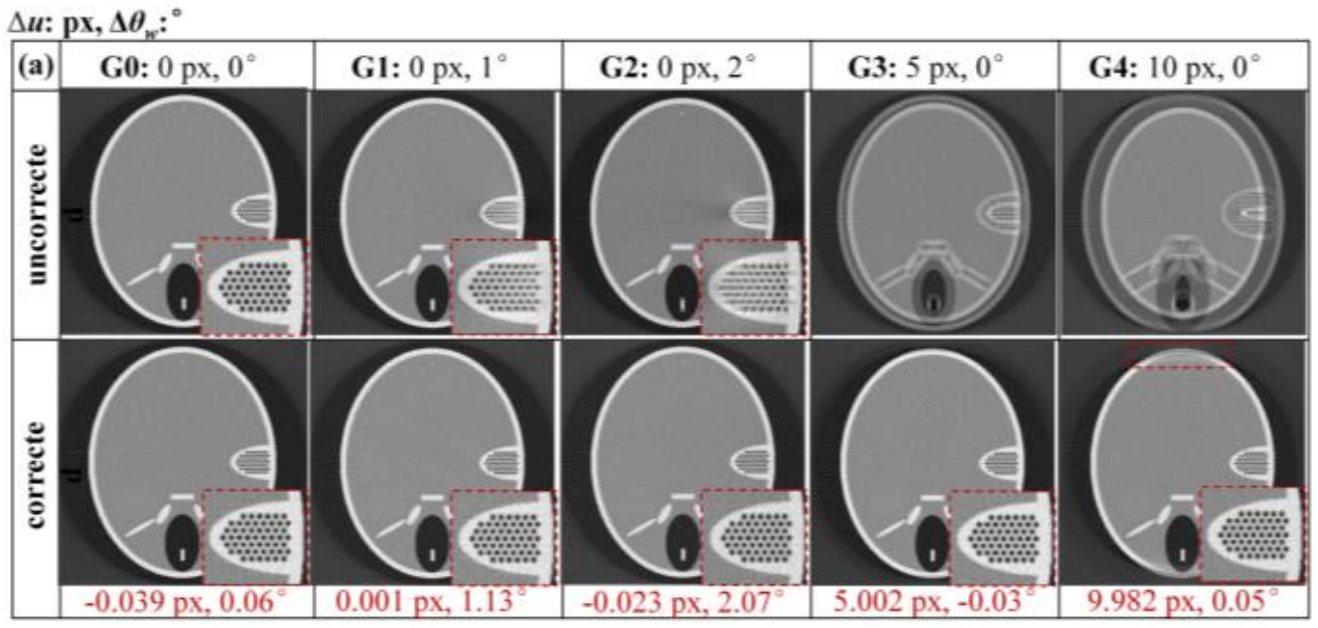

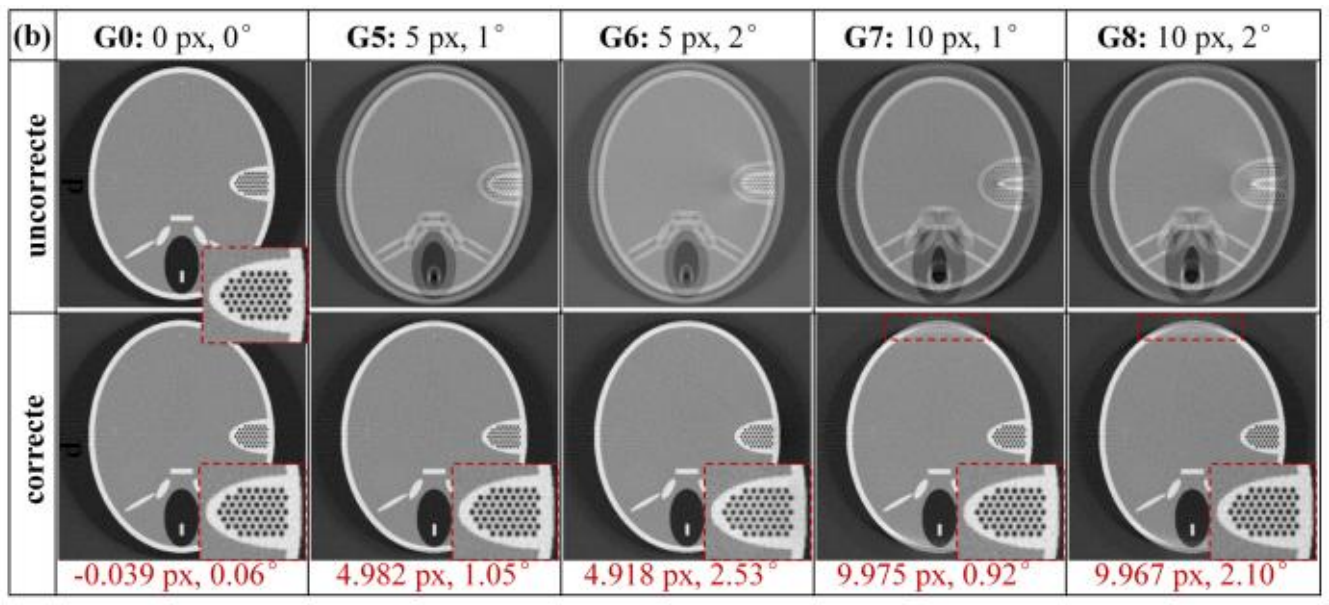

Fig. 4. Image slices before and after calibration in the basic performance experiments. (a) Groups G0–G4. (b) Groups G0 and G5–G8. Red labels report the estimated $\Delta u$ and $\Delta\theta_w$ values.

Across the nine cases, the mean absolute errors are 0.027 px for $\Delta u$ and 0.122° for $\Delta\theta_w$ (Figs. 5a and 5b). The largest angular error occurs in G6 (+0.529°), indicating a local ambiguity for that combined-error case. The remaining cases stay close to the imposed geometry, so this exception does not change the overall accuracy pattern.

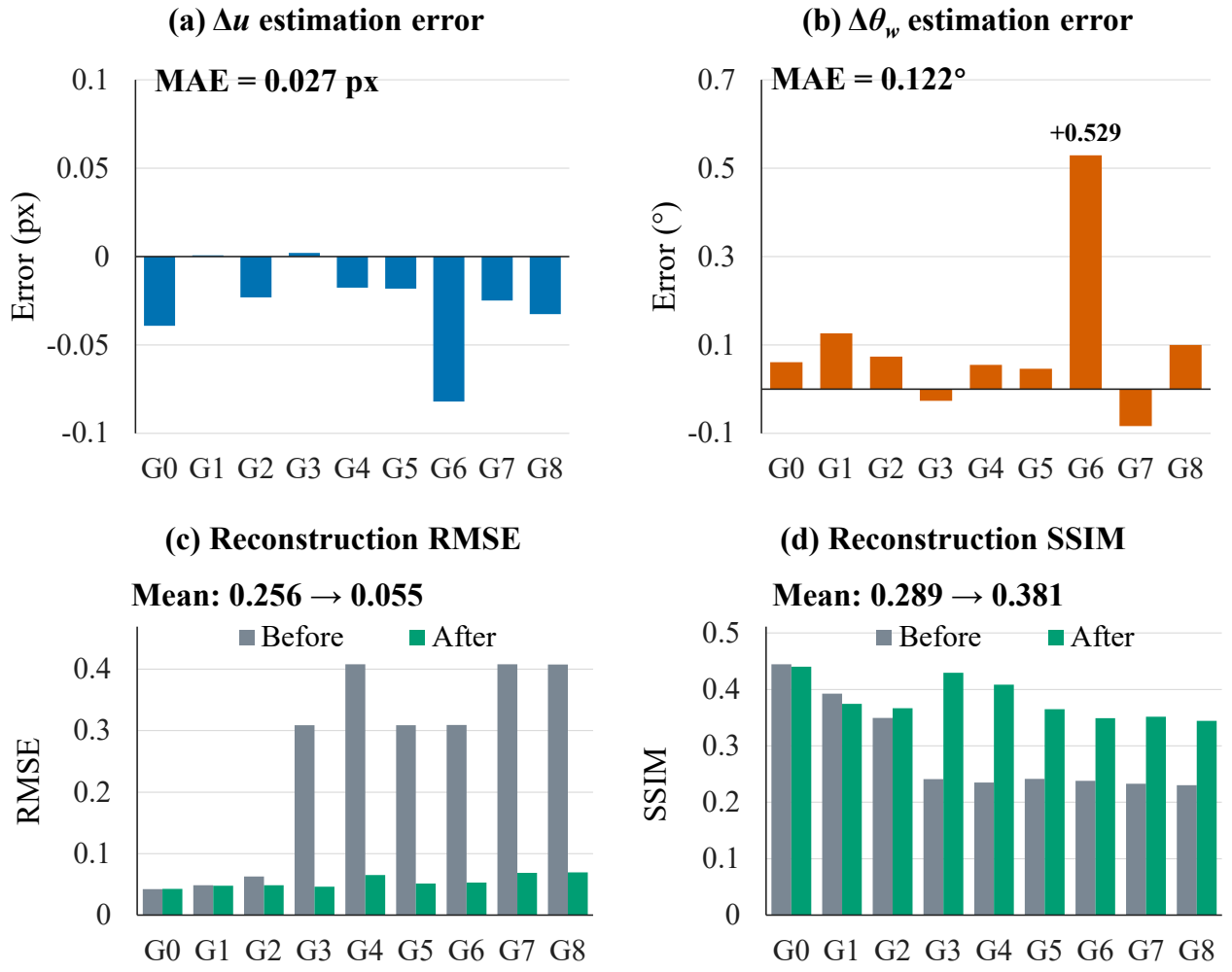

Fig. 5. Basic-performance results. (a) $\Delta u$ error. (b) $\Delta\theta_w$ error. (c) RMSE. (d) SSIM.

Mean RMSE decreases from 0.256 to 0.055 (78.55%), while mean SSIM increases from 0.289 to 0.381 (Figs. 5c and 5d). G0 changes negligibly, confirming that calibration does not disturb an already correct geometry. For G3–G8, RMSE falls from 0.309–0.408 to 0.046–0.070. The image metrics therefore agree with the parameter-error results over the tested grid.

## *B. Performance with Other Parameter Errors*

### *1) Experimental Setup*

The robustness study tests whether the two target parameters remain stable when the acquisition contains unmodeled errors. One or two additional errors are added to the ground-truth base case $\Delta u = 10$ px and $\Delta\theta_w = 2°$, while the algorithm still estimates only $\Delta u$ and $\Delta\theta_w$. The omitted terms are $\Delta SDD$, $\Delta SOD$, $\Delta v$, $\Delta\theta_u$, and $\Delta\theta_v$. Table II lists the baseline and 15 interference cases, and Poisson noise again uses $5 \times 10^4$ incident photons.

TABLE II
ROBUSTNESS TEST CONDITIONS

| Group | Error 1 | Error 2 | Group | Error 1 | Error 2 |
|---|---|---|---|---|---|
| R0 (baseline) | — | — | R8 | $\Delta SOD$ = 10 mm | $\Delta\theta_u$ = 5° |
| R1 | $\Delta SDD$ = 10 mm | — | R9 | $\Delta SOD$ = 10 mm | $\Delta\theta_v$ = 5° |
| R2 | $\Delta SOD$ = 10 mm | — | R10 | $\Delta SDD$ = 10 mm | $\Delta\theta_u$ = 5° |
| R3 | $\Delta v$ = 10 px | — | R11 | $\Delta\theta_u$ = 5° | $\Delta\theta_v$ = 5° |
| R4 | $\Delta\theta_u$ = 5° | — | R12 | $\Delta SDD$ = 10 mm | $\Delta v$ = 10 px |
| R5 | $\Delta\theta_v$ = 5° | — | R13 | $\Delta v$ = 10 px | $\Delta\theta_u$ = 5° |
| R6 | $\Delta SOD$ = 10 mm | $\Delta SDD$ = 10 mm | R14 | $\Delta v$ = 10 px | $\Delta\theta_v$ = 5° |
| R7 | $\Delta SOD$ = 10 mm | $\Delta v$ = 10 px | R15 | $\Delta SDD$ = 10 mm | $\Delta\theta_v$ = 5° |

### *2) Results and Analysis*

The single-interference cases isolate the effect of each omitted parameter. Calibration removes the dominant displacement and double contours in most cases (Fig. 6). The $\Delta SOD$ case retains scale distortion because the two-parameter model cannot correct magnification.

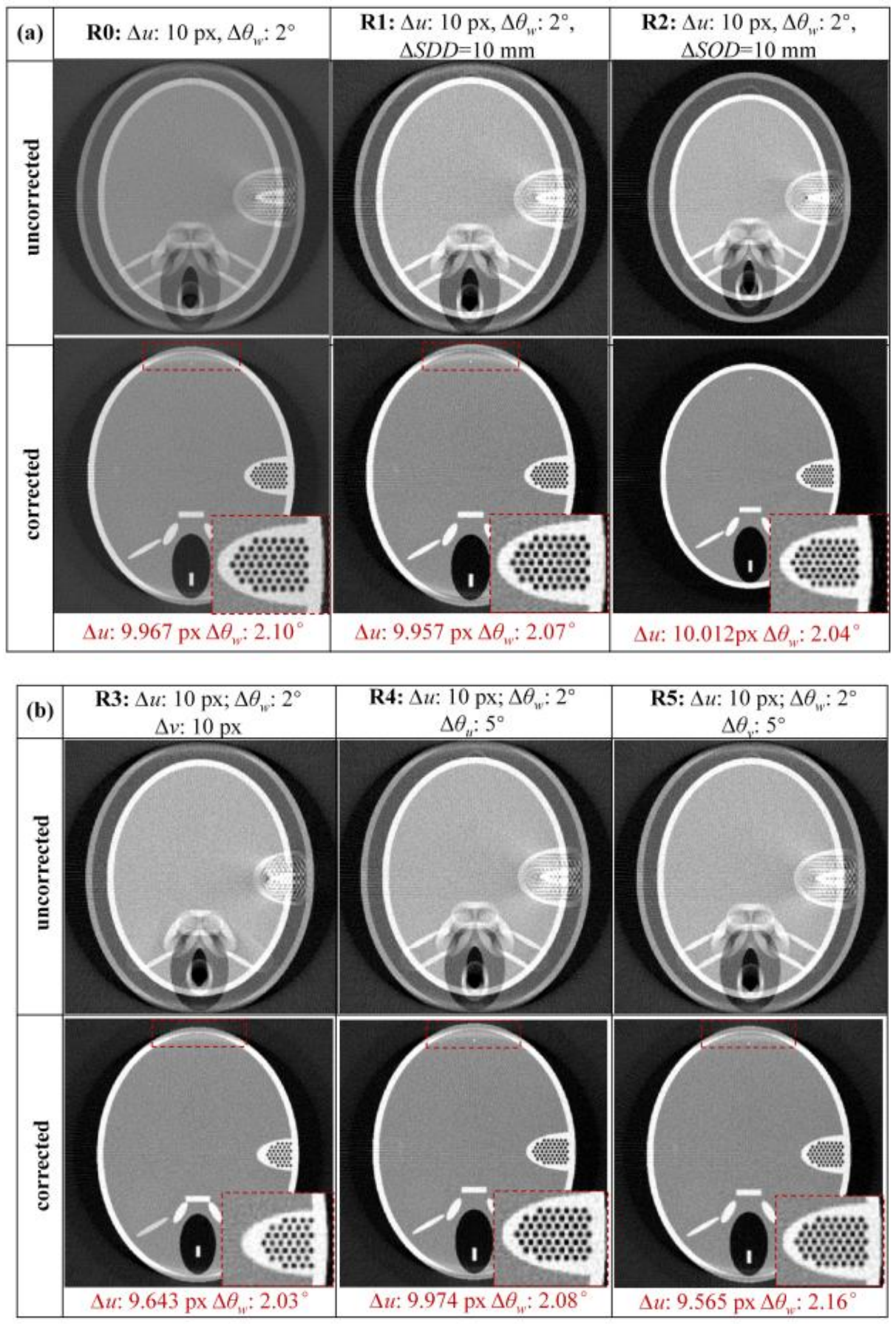

Fig. 6. Image slices before and after calibration in the single-parameter robustness experiments. (a) Groups R0–R2. (b) Groups R3–R5. Red labels report the estimated $\Delta u$ and $\Delta\theta_w$ values.

The estimates remain close to their imposed values under $\Delta SDD$, $\Delta SOD$, and $\Delta\theta_u$ interference (Fig. 7). Larger $\Delta u$ errors occur with $\Delta v$ and $\Delta\theta_v$ (−0.357 and −0.435 px), indicating coupling with unmodeled detector pose.

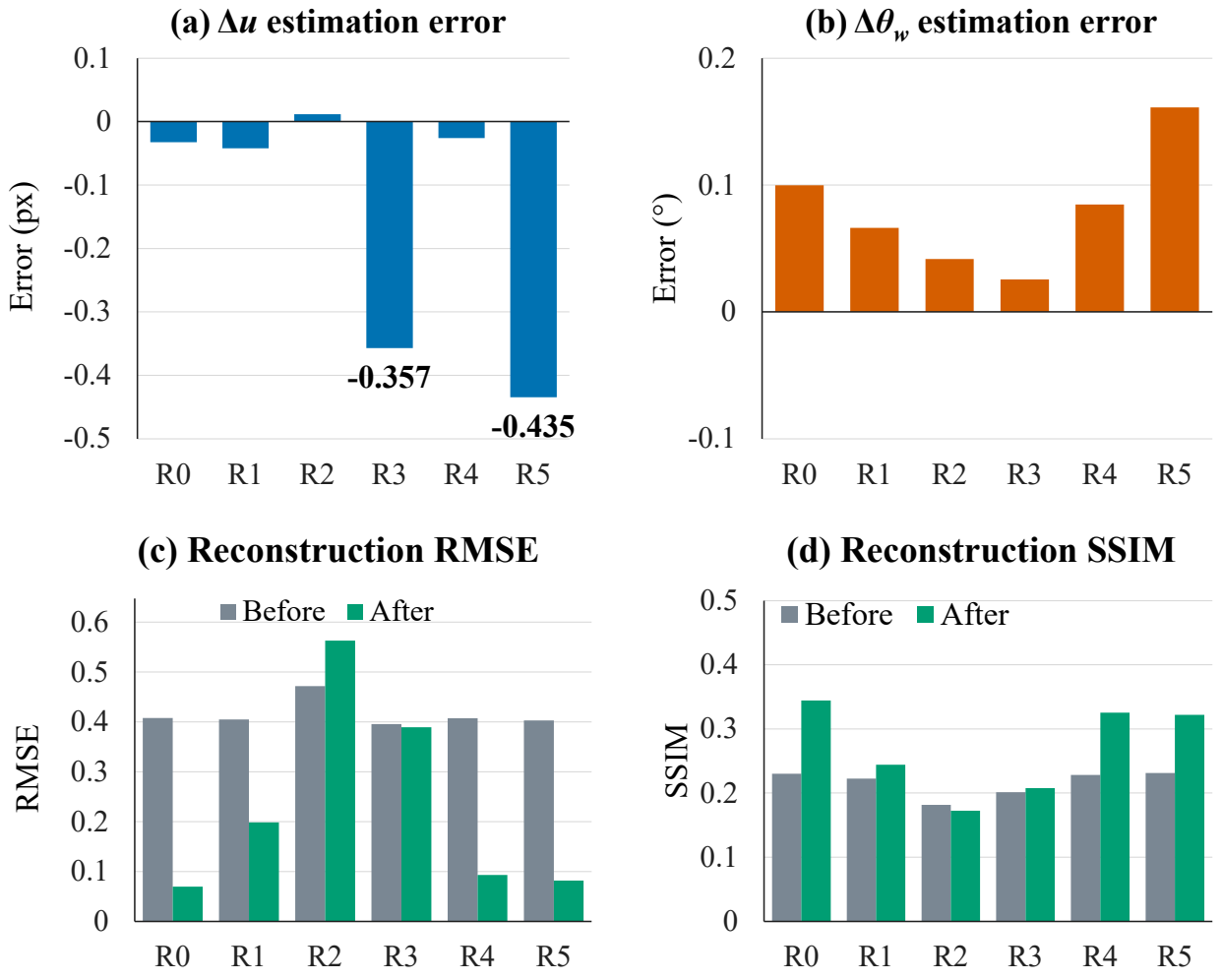

Fig. 7. Single-interference results. (a) $\Delta u$ error. (b) $\Delta\theta_w$ error. (c) RMSE. (d) SSIM.

Image quality improves under $\Delta SDD$, $\Delta\theta_u$, and $\Delta\theta_v$ interference, but not under $\Delta SOD$ or $\Delta v$. This difference is consistent with uncorrected magnification in the $\Delta SOD$ case and coupling between vertical detector pose and the two estimated parameters.

The combined-interference cases provide a stricter test because two omitted parameters can interact with the estimated pair. $\Delta SOD$ retains scale error, while $\Delta v$ or $\Delta\theta_v$ retains local deformation (Fig. 8). Even so, the dominant double contour is reduced in most cases. The $\Delta u$ error stays within 0.013 px for R6, R8, and R10, which exclude $\Delta v$ and $\Delta\theta_v$. With either vertical-pose error, it rises to 0.341–0.795 px. The $\Delta\theta_w$ error stays within 0.217° except for R11 (−0.568°), which combines two detector rotations. The image metrics show the same model boundary: $\Delta SOD$ retains magnification error, and $\Delta v$ yields little RMSE or SSIM improvement, as shown in Fig. 9.

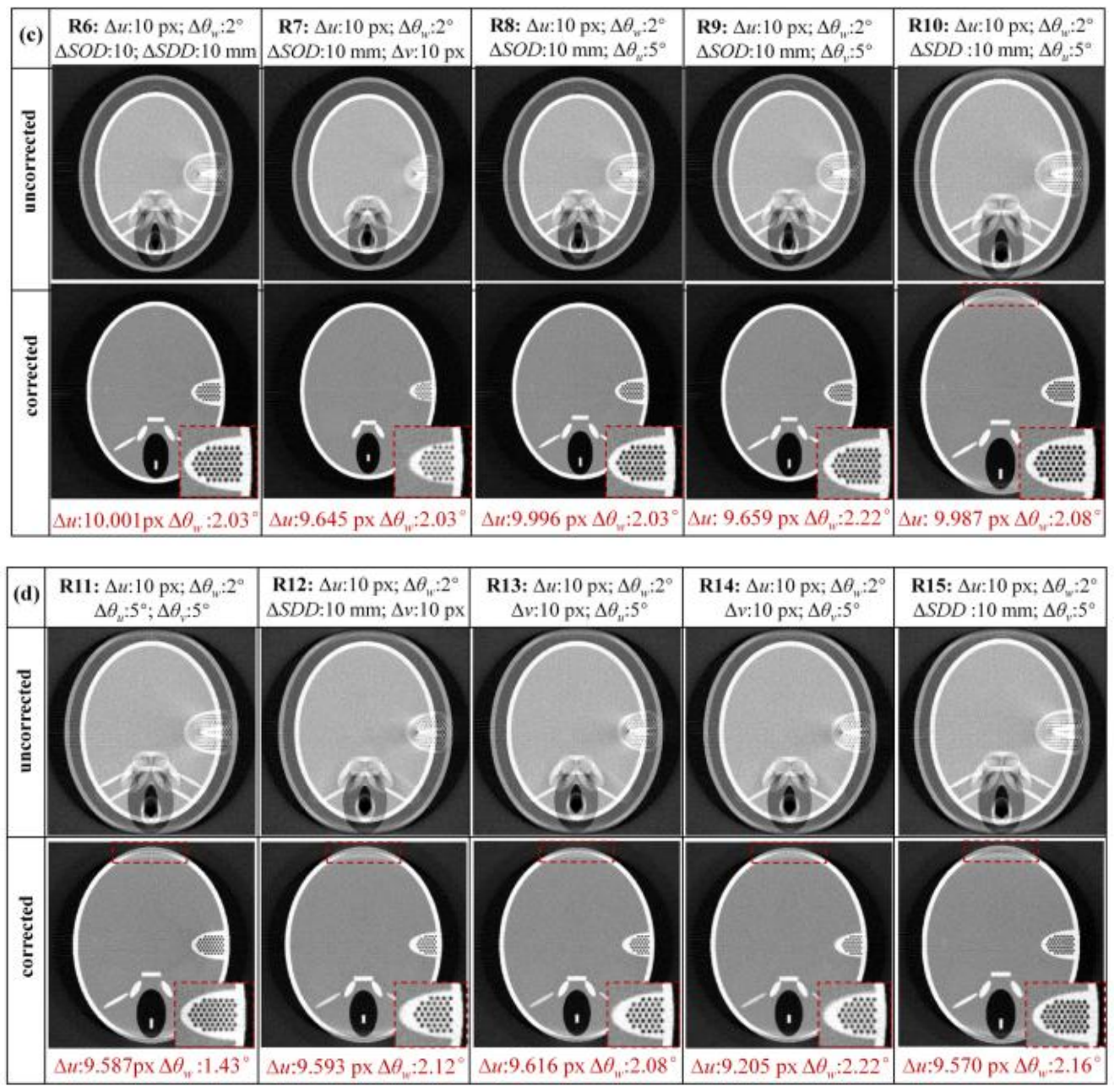

Fig. 8. Image slices before and after calibration in the two-parameter robustness experiments. (a) Groups R6–R10. (b) Groups R11–R15. Red labels report the estimated $\Delta u$ and $\Delta\theta_w$ values.

Across the 15 cases, the mean absolute errors are 0.268 px for $\Delta u$ and 0.127° for $\Delta\theta_w$. Accuracy degrades most with $\Delta v$ or $\Delta\theta_v$, whereas $\Delta SOD$ primarily leaves uncorrected magnification even when the estimated $\Delta u$ remains close to its imposed value. These results delimit what the two-parameter model can represent.

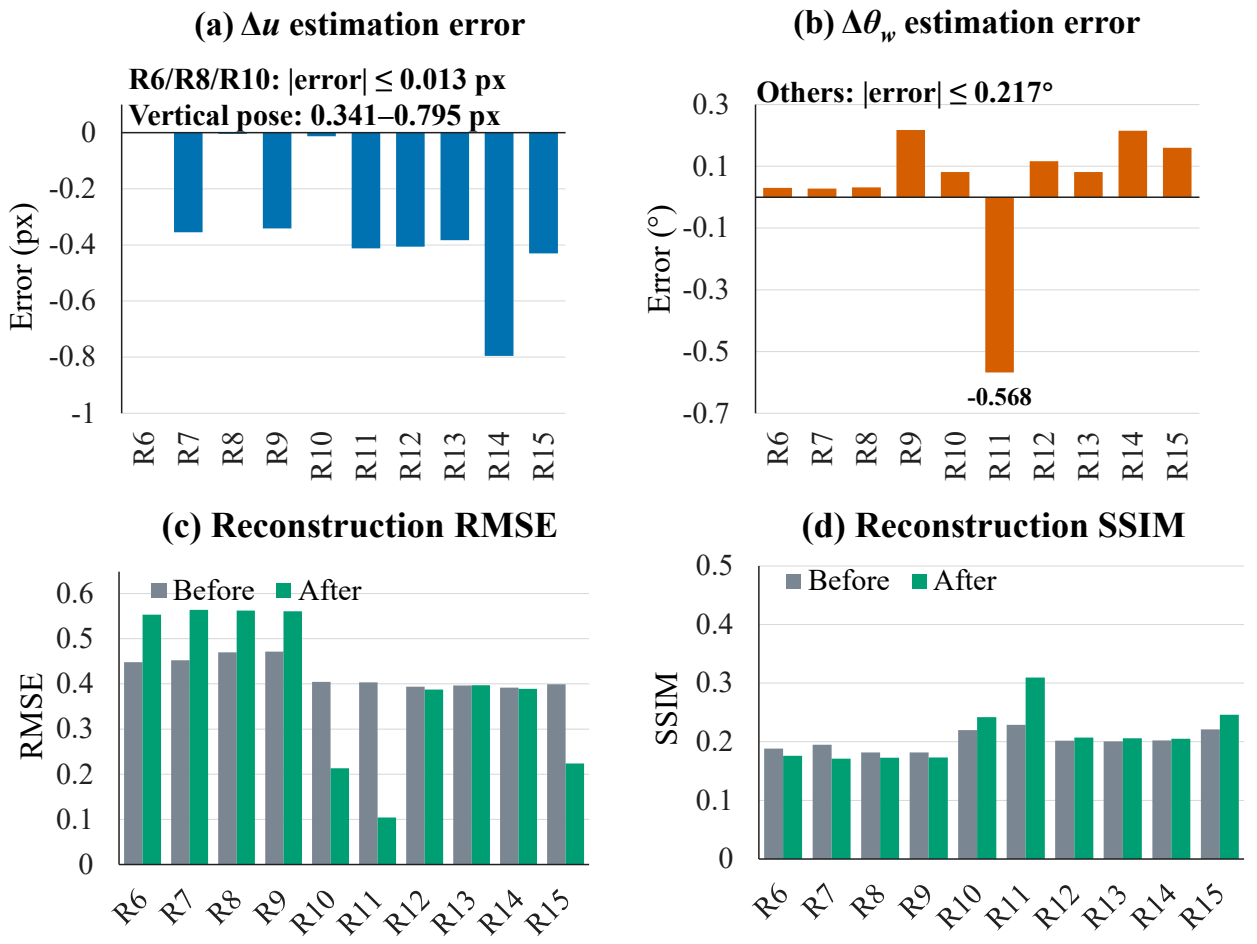

Fig. 9. Combined-interference results. (a) $\Delta u$ error. (b) $\Delta\theta_w$ error. (c) RMSE. (d) SSIM.

## *C. Comparison of Different Objective Functions*

### *1) Experimental Setup*

NGI is compared with the gradient correlation coefficient (GCC), normalized cross-correlation (NCC), normalized mutual information (NMI), and structural similarity (SSIM) using identical projections, initialization, and optimizer settings. The target geometry parameters are $\Delta u = -4$ px and $\Delta\theta_w = -1°$, with $5 \times 10^4$ incident photons.

### *2) Results and Analysis*

NGI, GCC, NCC, and NMI remove the dominant double contour, whereas the SSIM objective converges to a visibly incorrect solution (Fig. 10). The numerical estimates printed below Fig. 10 are from the same −4 px, −1° run used for the parameter-error and image-quality results in Fig. 11.

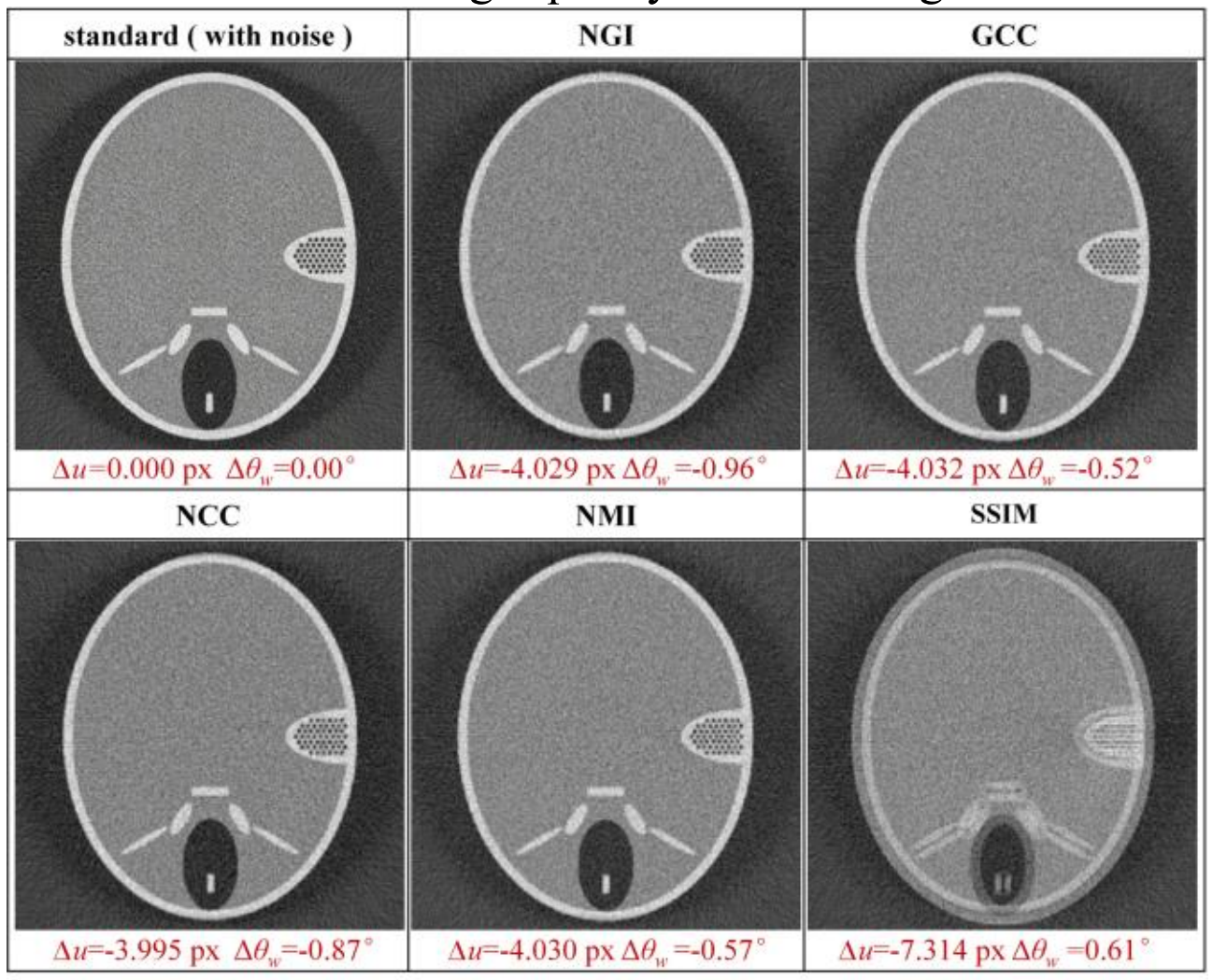

Fig. 10. Central slices for the objective-function comparison at $\Delta u = -4$ px and $\Delta\theta_w = -1°$. Values below each panel are the estimated geometry parameters. All panels use the same source display window; no denoising or sharpening is applied.

The signed errors are −0.029 px and +0.037° for NGI, −0.032 px and +0.478° for GCC, +0.005 px and +0.133° for NCC, and −0.030 px and +0.429° for NMI. The SSIM-objective run yields errors of −3.314 px and +1.607°. These results show that objectives producing visually improved images do not necessarily identify the same geometry.

NGI, GCC, NCC, and NMI give similar post-calibration RMSE (0.181–0.198) and SSIM (0.202–0.209), despite their different parameter errors. The SSIM-objective run performs worse, with RMSE 0.238 and SSIM 0.127. Comparable image metrics can therefore coexist with different geometric estimates. In this test, NGI gives the smallest rotation error (0.037°) while retaining a small offset error (0.029 px).

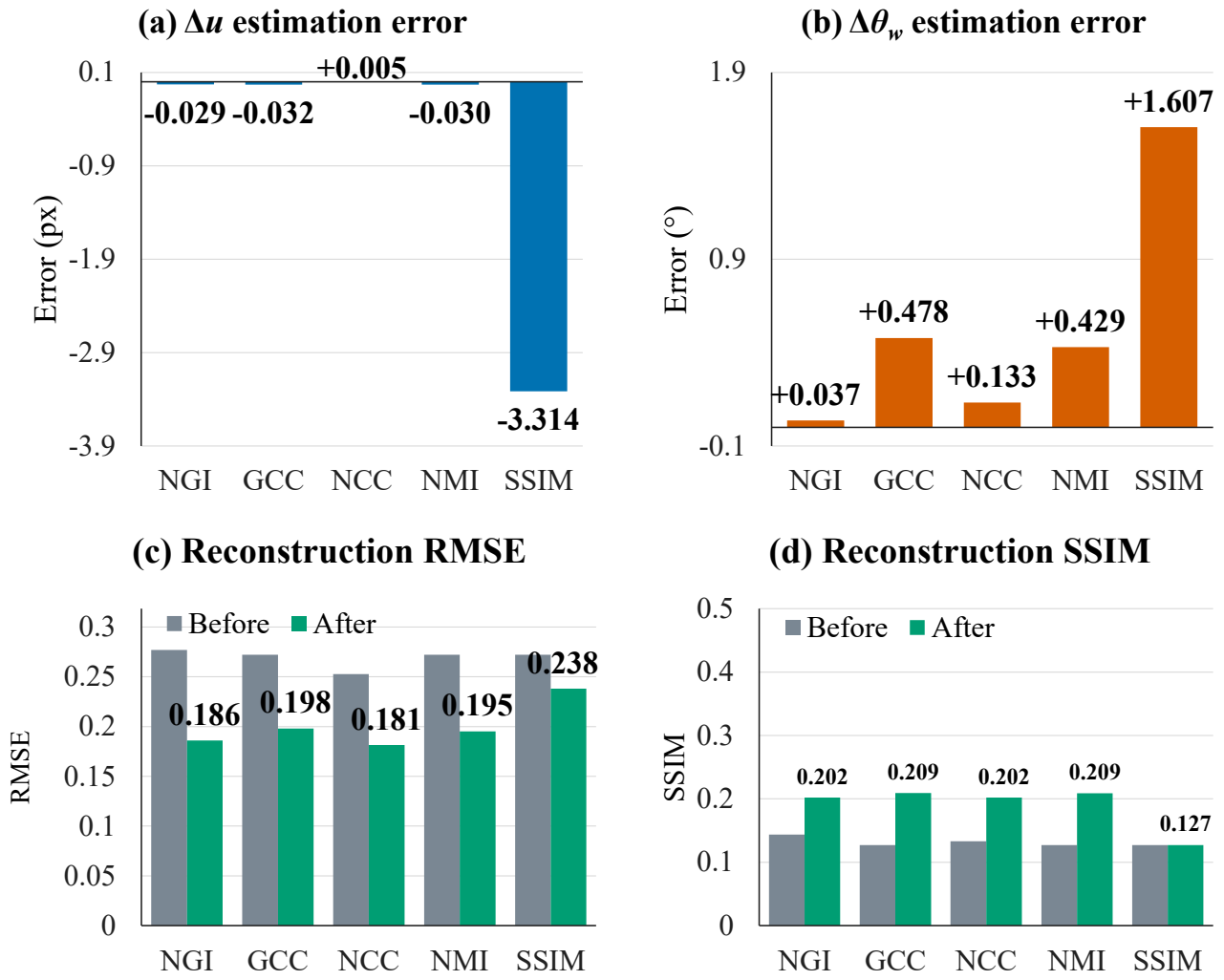

Fig. 11. Objective-function comparison for $\Delta u = -4$ px and $\Delta\theta_w = -1°$. (a) $\Delta u$ estimation error. (b) $\Delta\theta_w$ estimation error. (c) RMSE before and after calibration. (d) SSIM before and after calibration.

## *D. Comparison With the Epipolar-Geometry Method*

### *1) Experimental Setup*

Reference-volume calibration [20] estimates per-view projection matrices from a pre-acquired 3D volume and therefore addresses a different problem. We instead compare with the projection-domain G-ECC method of Luo et al. [18], which estimates geometry from the scan data without a reference volume.

The Luo-type G-ECC formulation [18] is evaluated without additional truncation-robust weighting. Both methods receive the same projections, nominal geometry, search ranges, and acquisition direction. G-ECC evaluates measured Radon-plane derivatives and therefore requires adequate plane-integral support; NGI compares measured and reprojected gradients on their common detector support. For the proposed method, a fixed 30-column half-cosine taper is applied only to the projection copy entering each candidate FDK reconstruction; the measured projections used by NGI are not tapered. The experiment tests this specified baseline and does not represent every truncation-aware epipolar-consistency variant.

Paired Poisson projections ($I_0 = 5 \times 10^4$) are generated for C1 ($\Delta u = 5$ px, $\Delta\theta_w = 2°$), C2 (10 px, 1°), and C3 (10 px, 2°). To create physical lateral truncation, the complete 3D phantom is translated by 0, 0.60, or 0.90 mm along the scanner $x$-axis before cone-beam forward projection. No detector columns are cropped, zeroed, completed, or extrapolated after acquisition. Because the displaced object rotates about the scanner axis, detector-edge contact and lost support vary with view. The projection geometry, Poisson realization, and search ranges ($\Delta u$: ±40 px; $\Delta\theta_w$: ±5°) are matched between methods.

### *2) Experimental Results*

Fig. 12 compares C1 central-slice reconstructions for the centered phantom and a 0.60-mm physical object offset. The header gives the preset C1 perturbations, $\Delta u = 5$ px and $\Delta\theta_w = 2°$. Red values beneath the panels are the parameter estimates, not estimation errors.

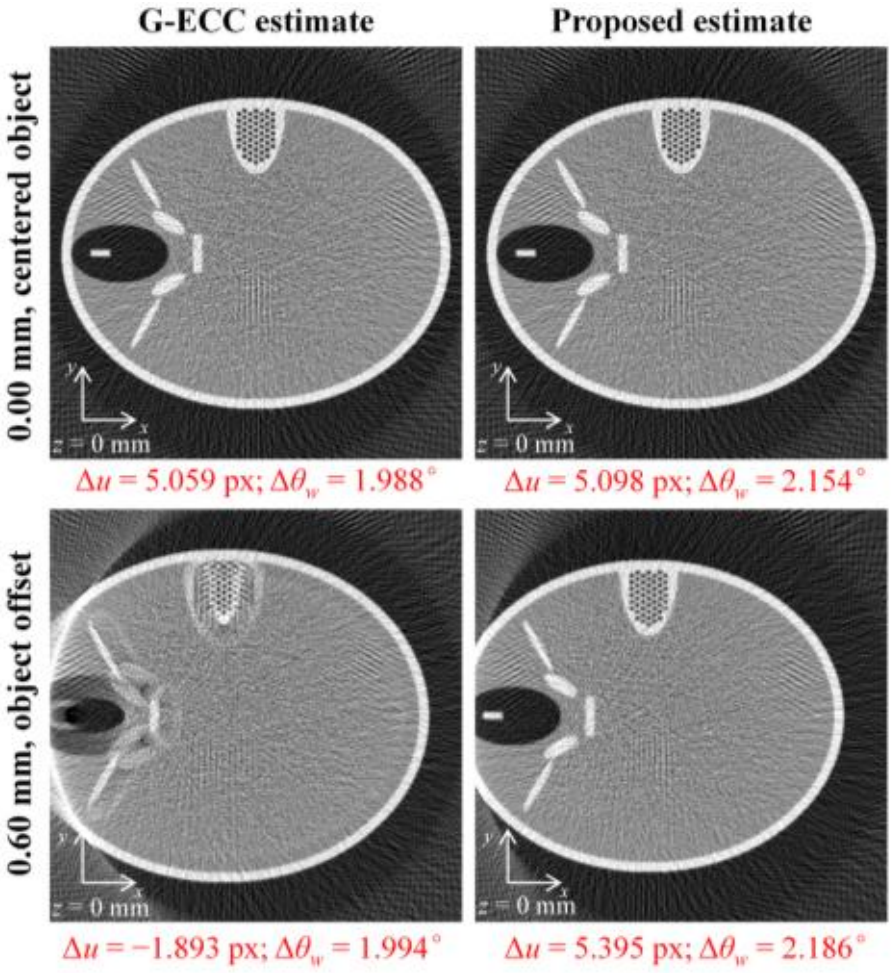

Fig. 12. Matched, untapered C1 central-slice direct-FDK reconstructions using the G-ECC and proposed geometry estimates for the centered object and after a 0.60-mm physical translation before forward projection. The preset perturbations are $\Delta u = 5$ px and $\Delta\theta_w = 2°$. Red labels report the estimated parameter values. No detector columns are cropped or zeroed after acquisition. The internal detector-edge taper used during proposed-method calibration is disabled for both columns so that only the estimated geometry differs. The coordinate axes and $z = 0$ mm slice are indicated, and one display window is used. The physically clipped boundary and residual radial streaks remain; no completion, extrapolation, denoising, or sharpening is applied.

The signed errors plotted in Fig. 13 are obtained by subtracting the presets from these estimates. For example, the displaced-object G-ECC estimate $\Delta u = -1.893$ px corresponds to a signed error of −6.893 px. Both estimates are applied with the same fixed-geometry, untapered direct FDK, and the proposed calibration-loop taper is disabled for both columns. The clipped left object boundary and residual radial streaks remain because geometry calibration cannot recover attenuation that was never measured. The 0.90-mm condition and all three predefined geometries are summarized in Fig. 13. All panels use the $z = 0$ mm slice and one fixed display window.

Fig. 13 plots the absolute C1–C3 errors computed from the estimates as |estimate − preset| at each object position. For C1, the 0- and 0.60-mm G-ECC offset errors derived from Fig. 12 are 0.059 and 6.893 px, while the proposed errors are 0.098 and 0.395 px. Across C1–C3, the mean offset errors at 0, 0.60, and 0.90 mm are 0.055, 4.123, and 0.886 px for G-ECC and 0.192, 0.227, and 0.278 px for the proposed method. The corresponding mean rotation errors are 0.030°, 0.043°, and 0.029° for G-ECC and 0.147°, 0.125°, and 0.080° for the proposed method. The individual curves show that the nonmonotonic G-ECC offset response depends on the predefined geometry and truncation pattern; it is not a monotonic law. The means are descriptive averages over three fixed cases, not confidence intervals over repeated noise or optimizer seeds.

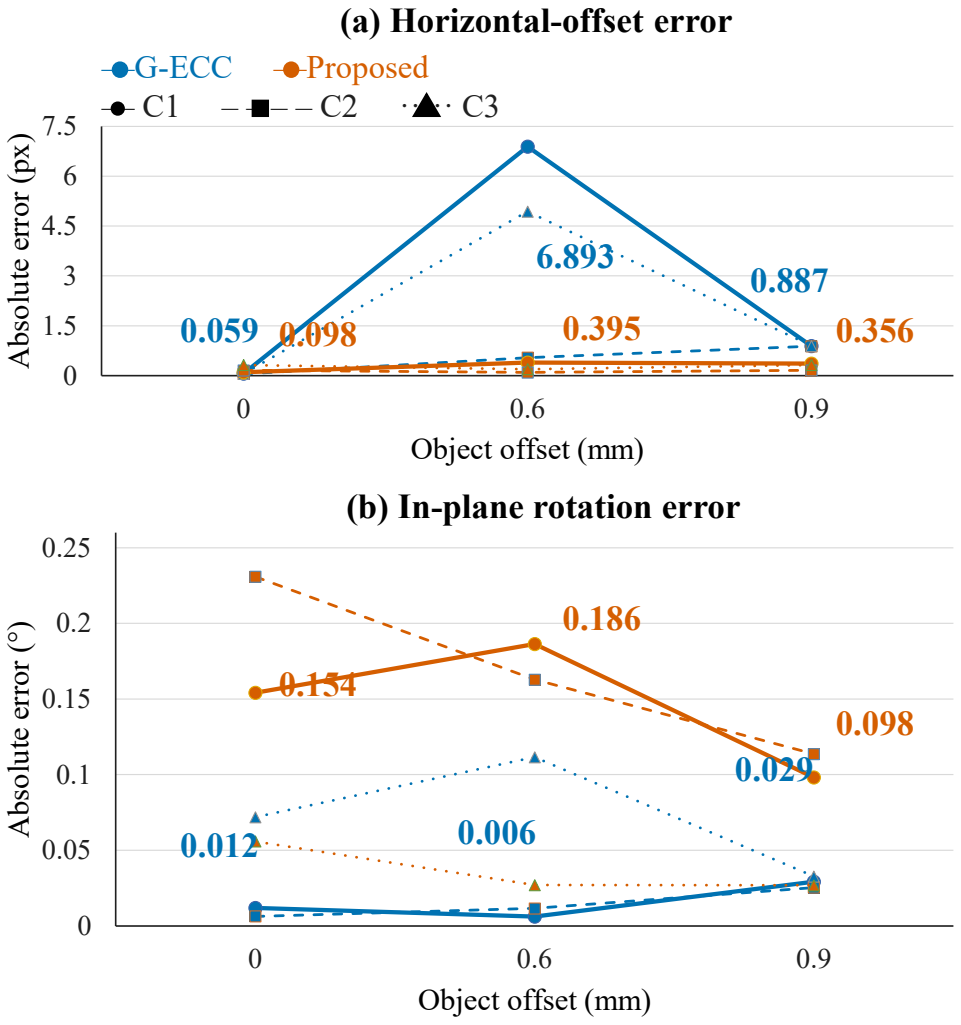

Fig. 13. Individual absolute $\Delta u$ and $\Delta\theta_w$ errors for C1–C3 at object offsets of 0, 0.60, and 0.90 mm applied before forward projection. Solid, dashed, and dotted curves identify C1, C2, and C3, respectively; the labelled C1 values at 0 and 0.60 mm correspond directly to Fig. 12, and the 0.90-mm values complete the third predefined position. No post-acquisition cropping, zeroing, completion, or extrapolation is used. Error bars are omitted because the curves are predefined geometries rather than repeated stochastic trials; descriptive means are reported in the text.

Physical object displacement produces view-dependent lateral truncation. At 0.60 mm, G-ECC converges to an incorrect horizontal-offset solution for C1 and C3; at 0.90 mm, it returns closer to the imposed offset. The proposed method is more stable for $\Delta u$ in the tested displaced-object cases, whereas G-ECC remains more accurate for $\Delta\theta_w$ at all three object positions.

Lateral truncation makes the differentiated plane integrals used by G-ECC incomplete. NGI avoids explicit epipolar integrals by comparing gradients on the shared detector support, but it neither restores the missing object boundary nor removes FDK truncation artifacts. The comparison therefore concerns calibration stability, not recovery of unmeasured attenuation.

## *E. Practical Experiments*

### *1) Experimental Setup*

Volcanic-rock and chicken scans provide complementary practical tests (Figs. 14–16). Fig. 14 shows the CBCT system and volcanic-rock sample. The rock contains high-contrast boundaries and small pores, whereas the chicken contains lower-contrast soft-tissue and fibrous structure. The two objects therefore probe different contrast and texture regimes.

Each scan contains 1440 projections over 360° from a 3072 × 3072 detector with 0.139-mm pixels at 110 kV and 100 μA. *SOD* is 90 mm for volcanic rock and 110 mm for chicken; *SDD* is 800 mm for both.

Both scans use Algorithm 2 with $\Delta u \in [-300, 300]$ px, $\Delta\theta_w \in [-4°, 4°]$, and initial steps of 2 px and 1°. Reported $\Delta u$ estimates are converted from detector pixels to millimeters using the 0.139-mm detector pitch. Final FDK reconstructions use a 1024 × 1024 grid.

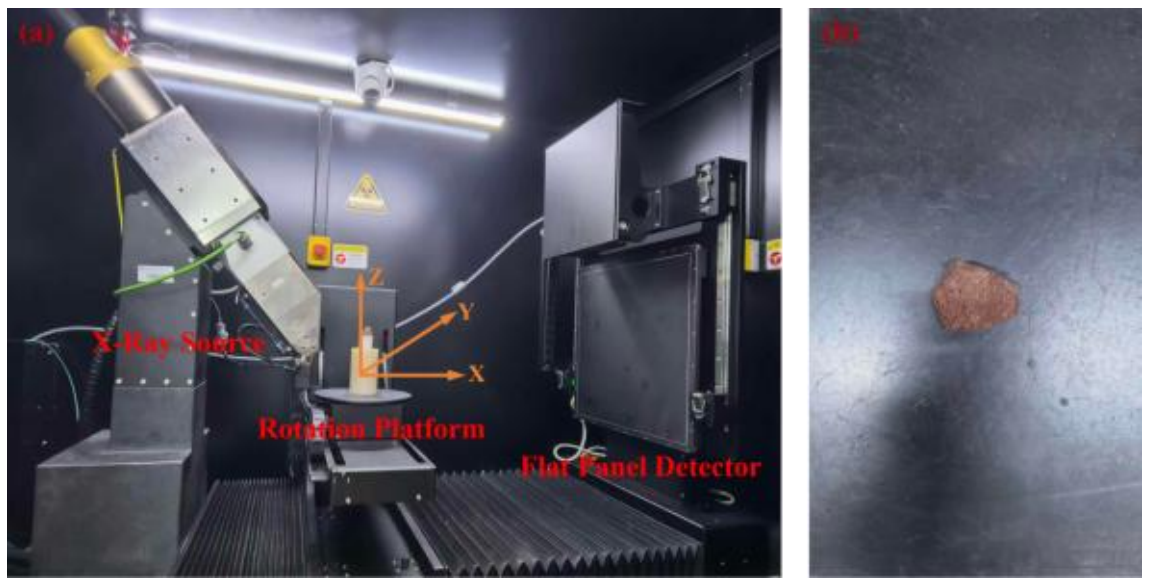

Fig. 14. Laboratory CBCT system and scanned samples. (a) CBCT system. (b) Volcanic-rock sample.

### *2) Non-Truncated Projection Experiments*

Because practical scans lack geometric ground truth, they cannot establish absolute parameter accuracy. Evaluation therefore uses two observable criteria: consistency of repeated estimates and reduction of misalignment artifacts such as double contours. The practical results are interpreted within these limits. For volcanic rock, calibration sharpens the outer contour and pore boundaries and reduces double contours (Fig. 15), with estimates $\Delta u = 0.649$ mm and $\Delta\theta_w = -0.10°$.

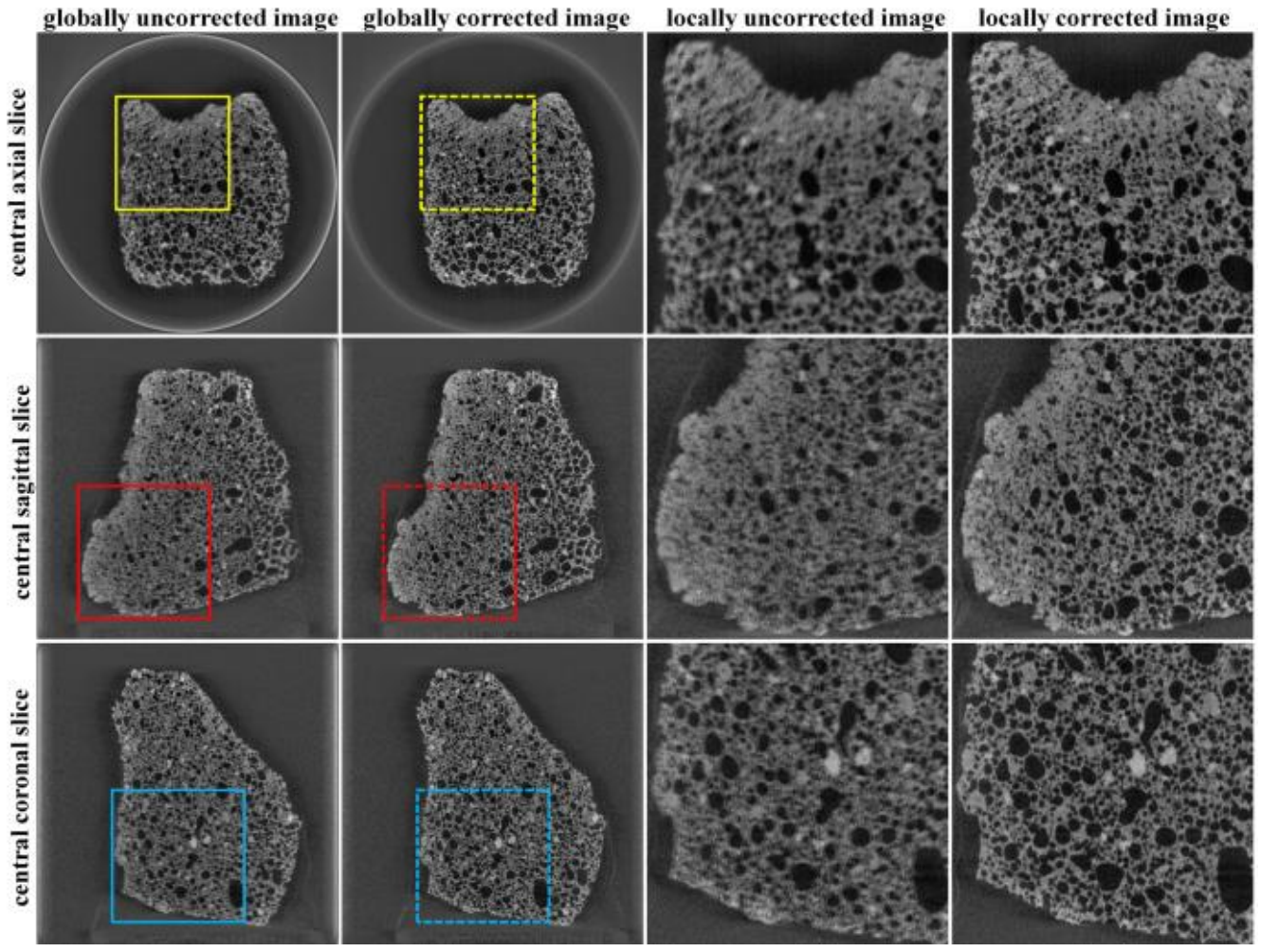

Fig. 15. Reconstructed volcanic-rock slices before and after calibration.

For chicken specimen, our calibration improves tissue-boundary continuity and fibrous texture (Fig. 16), with estimates $\Delta u = -6.796$ mm and $\Delta\theta_w = -0.1165°$.

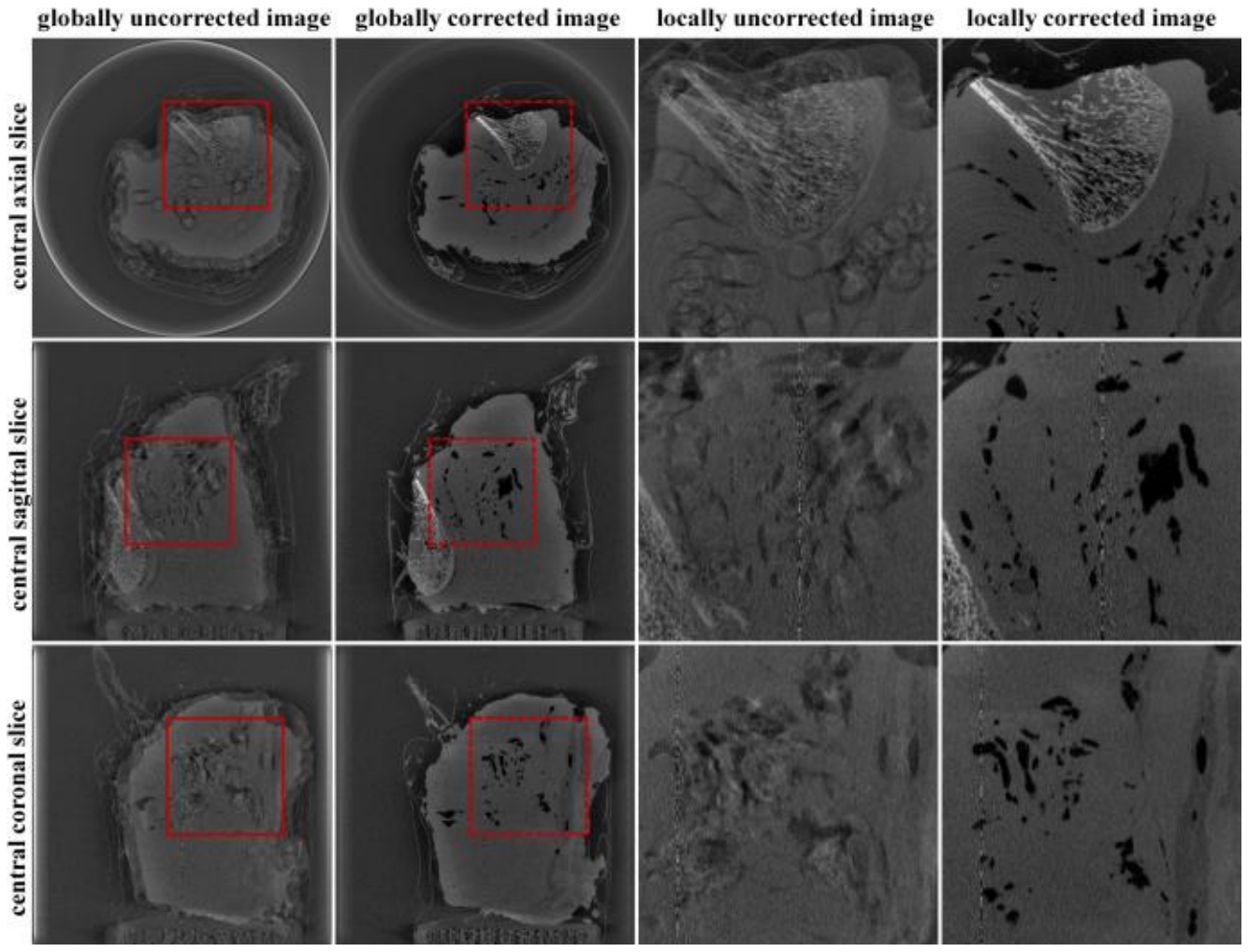

Fig. 16. Reconstructed chicken slices before and after calibration.

### *3) Truncated Projection Experiment*

The PCB dataset comprises 1799 valid projections acquired with 0.1-mm detector pixels at $SOD = 154.188$ mm and $SDD = 747.938$ mm. As shown in Fig. 17, the object projection reaches both lateral detector boundaries, producing genuine lateral truncation. The measured projections are calibrated and reconstructed without data completion or extrapolation.

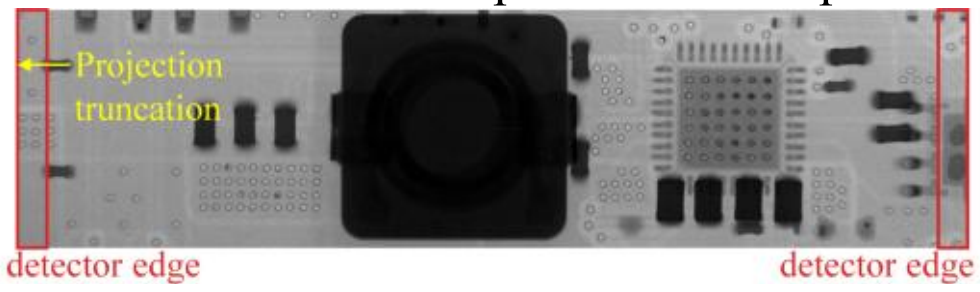

Fig. 17. Representative measured PCB projection showing lateral truncation at both detector boundaries.

Because no metrological ground truth is available, this experiment evaluates cross-subset repeatability and reconstruction quality rather than absolute calibration accuracy. Three interleaved full-rotation subsets (R1–R3) provide matched angular views for both methods under identical acquisition direction and search ranges. As shown in Table III, G-ECC reaches the +5° search boundary in every subset, whereas the proposed estimates remain tightly clustered for both $\Delta u$ and $\Delta\theta_w$.

TABLE III
CALIBRATION REPEATABILITY ON TRUNCATED PCB DATA

| Subset | G-ECC $\Delta u$ (px) | Proposed $\Delta u$ (px) | G-ECC $\Delta\theta_w$ (°) | Proposed $\Delta\theta_w$ (°) |
| --- | --- | --- | --- | --- |
| R1 | −20.858 | 2.166 | 5.000 | −0.460 |
| R2 | −21.008 | 2.200 | 5.000 | −0.461 |
| R3 | −22.338 | 2.680 | 5.000 | −0.469 |

Figure 18 compares full-resolution direct-FDK reconstructions obtained from all 1799 projections using the R1 estimates. Both methods use the same measured acquisition direction, reconstruction settings, display window, and region of interest, with no data completion or image post-processing.

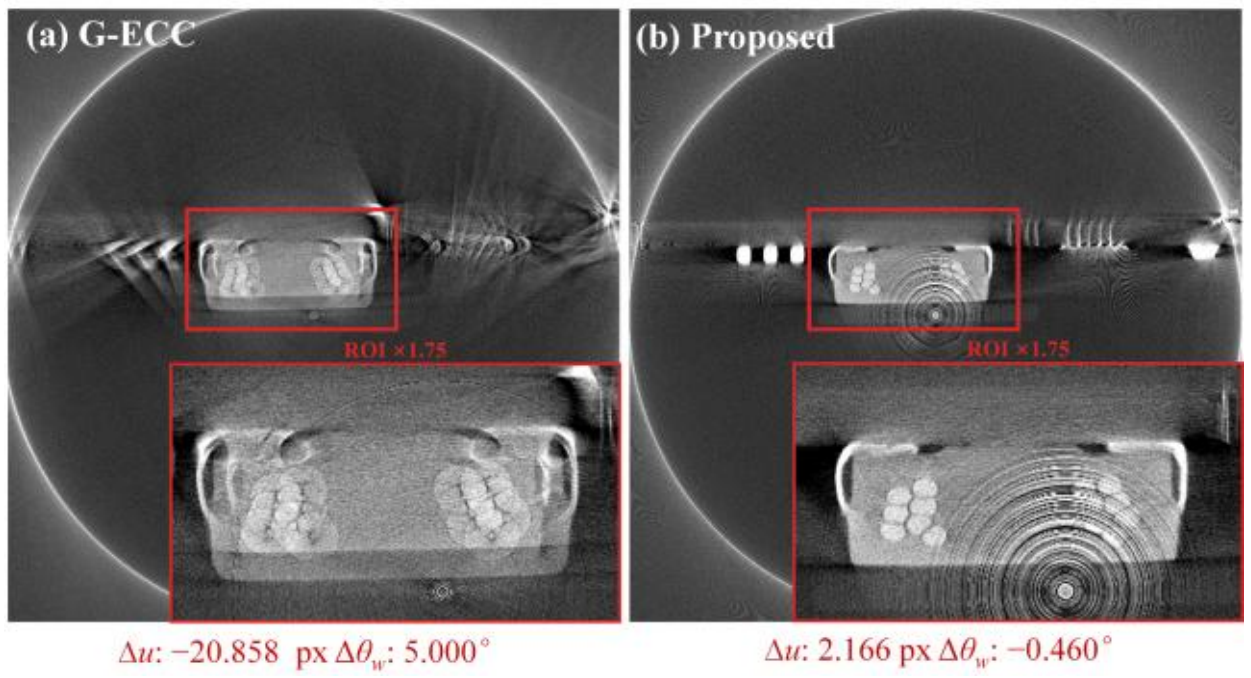

Fig. 18. Full-resolution direct-FDK reconstructions from the same truncated PCB projections using the R1 estimates. (a) G-ECC geometry ($\Delta u = -20.858$ px; $\Delta\theta_w = +5.000°$). (b) Proposed geometry ($\Delta u = 2.166$ px; $\Delta\theta_w = -0.460°$). Identical display windows and regions of interest are used, and the insets are magnified 1.75×.

Because the acquisition direction is fixed, the observed differences arise from the estimated geometry rather than a reversed rotation direction. The proposed geometry more clearly preserves the central component boundary, solder-pad cluster, and right-side lead group, whereas the G-ECC result shows stronger displacement and blur. Without geometric ground truth, this comparison supports relative reconstruction quality but not absolute calibration accuracy.

# IV. DISCUSSION

## *A. Interpretation and Scope*

The sensitivity study identifies a practical two-parameter operating model. It first ranks how isolated perturbations degrade the selected phantom. The marginal response then asks whether a second perturbation adds degradation beyond $\Delta u$, while the ratio in Fig. 2 compares the paired response with the sum of the two single-parameter responses. These image-based measures guide model reduction, but they do not prove a unique NGI optimum. The local ambiguity in G6 and the omitted-error cases show that different geometries can retain similar image metrics when object structure or the restricted model supplies insufficient independent information.

The displaced-object results reflect both the calibration objective and the reconstruction used inside the proposed loop. Standard G-ECC differentiates Radon-plane integrals, whose support becomes incomplete under lateral truncation. The proposed loop instead compares measured and reprojected gradients on their common sampled support. Its fixed half-cosine taper acts only on the FDK input and reduces the ramp-filter response to the detector-edge discontinuity; it does not restore missing attenuation. Because no ablation separates the taper, NGI components, and optimizer, the observed offset stability applies to the integrated pipeline. G-ECC retains better rotation accuracy, and Fig. 12 shows that the clipped boundary and residual truncation streaks remain when both methods use the same untapered final reconstruction. The comparison is therefore limited to the Luo-type, truncation-unaware baseline evaluated here.

The objective-function experiment provides a complementary observation. NGI, GCC, NCC, and NMI produce similar post-calibration RMSE and SSIM despite different rotation estimates, indicating that image metrics can be insensitive along a shallow geometric direction after the dominant artifacts are removed. NGI yields the smallest rotation error while retaining a subpixel offset error in this test; a broader ranking would require additional objects, noise realizations, and optimizer seeds.

The measured scans test transfer rather than absolute accuracy. Volcanic-rock and chicken data assess visible double contours in two contrast regimes; PCB subsets assess repeatability under truncation. Within each method comparison, projection support, acquisition direction, display window, and post-processing are fixed, but no measured dataset supplies metrological geometry. The $+5°$ G-ECC values are therefore boundary-censored search outcomes, not unconstrained-optimum measurements.

## *B. Limitations and Future Work*

The half-cosine taper suppresses cutoff-induced streaking but cannot recover missing attenuation, so residual bias and radial artifacts remain under lateral truncation. The two-parameter model also cannot represent or correct appreciable $\Delta SOD$, $\Delta SDD$, $\Delta v$, or out-of-plane rotations. Any extension should therefore be preceded by objective-surface or conditioning analysis rather than an assumption of independent parameter constraints. Accordingly, the one-way statement in (1) treats projection agreement as necessary at the true geometry, not sufficient for uniqueness under finite noisy sampling.

C1–C3 are predefined geometries, not repeated Poisson or optimizer trials. Fig. 13 therefore shows the individual cases, while the mean values reported in the text are descriptive summaries without confidence intervals or failure rates. Quantifying uncertainty requires paired noise and optimizer seeds, initialization sweeps, and more truncation patterns. Measured data also lack calibrated ground truth, and the evaluated G-ECC baseline does not include additional truncation-robust weighting. Claims are restricted to the observed failure mode and setup.

Practical efficiency depends on the projector, hardware, view count, and reconstruction grid. Without a hardware-normalized benchmark, this study makes no real-time claim. Future studies should report runtime for matched inputs on specified hardware, repeat experiments across optimizer seeds and objects, and test helical or noncircular trajectories separately because their redundancy and identifiability differ from those of the circular case.

# V. CONCLUSIONS

This work presents a phantom-free circular-CBCT calibration method that estimates horizontal detector offset and in-plane rotation by maximizing three-dimensional projection-domain NGI. A sensitivity study defines a two-parameter operating model, and a two-stage covariance-adaptive Gaussian search optimizes the reconstruction–forward-projection objective. In the tested simulations, the method gives subpixel offset error and remains more stable than standard Luo-type G-ECC for horizontal offset under lateral truncation, while G-ECC retains smaller rotation error. Practical scans show repeatable estimates and reduced double contours without establishing absolute accuracy. The conclusions are therefore limited to the reported circular geometry, parameter ranges, sampling, and comparator configuration.

# REFERENCES

[1] D. A. Jaffray, J. H. Siewerdsen, J. W. Wong, and A. A. Martinez, “Flat-panel cone-beam computed tomography for image-guided radiation therapy,” *Int. J. Radiat. Oncol. Biol. Phys.*, vol. 53, no. 5, pp. 1337–1349, Aug. 2002, doi: 10.1016/S0360-3016(02)02884-5.

[2] M. K. Doan, J. R. Long, E. Verhey, A. Wyse, K. Patel, and J. A. Flug, “Cone-beam CT of the extremities in clinical practice,” *RadioGraphics*, vol. 44, no. 3, Mar. 2024, Art. no. e230143, doi: 10.1148/rg.230143.

[3] A. Chong, S. P. Weinstein, E. S. McDonald, and E. F. Conant, “Digital breast tomosynthesis: Concepts and clinical practice,” *Radiology*, vol. 292, no. 1, pp. 1–14, Jul. 2019, doi: 10.1148/radiol.2019180760.

[4] A. du Plessis, I. Yadroitsev, I. Yadroitsava, and S. G. Le Roux, “X-ray microcomputed tomography in additive manufacturing: A review of the current technology and applications,” *3D Print. Addit. Manuf.*, vol. 5, no. 3, pp. 227–247, Sep. 2018, doi: 10.1089/3dp.2018.0060.

[5] H. Duba-Sullivan, A. Pramanik, V. Singanallur, and A. Ziabari, “Plug-and-play with 2.5D artifact reduction prior for fast and accurate industrial computed tomography reconstruction,” *J. Nondestruct. Eval.*, vol. 44, no. 4, Dec. 2025, Art. no. 147, doi: 10.1007/s10921-025-01239-0.

[6] C. Guo, P. Ni, Z. Qi, and K. Fu, “Scattering correction method for cone-beam X-ray CT based on a slanted-hole scattering correction plate,” *High Power Laser Part. Beams*, vol. 36, no. 7, Jul. 2024, Art. no. 074004, doi: 10.11884/HPLPB202436.230362.

[7] M. Ferrucci, R. K. Leach, C. Giusca, S. Carmignato, and W. Dewulf, “Towards geometrical calibration of X-ray computed tomography systems—A review,” *Meas. Sci. Technol.*, vol. 26, no. 9, Sep. 2015, Art. no. 092003, doi: 10.1088/0957-0233/26/9/092003.

[8] F. Noo, R. Clackdoyle, C. Mennessier, T. A. White, and T. J. Roney, “Analytic method based on identification of ellipse parameters for scanner calibration in cone-beam tomography,” *Phys. Med. Biol.*, vol. 45, no. 11, pp. 3489–3508, Nov. 2000, doi: 10.1088/0031-9155/45/11/327.

[9] H. Yang, K. Kang, and Y. Xing, “Geometry calibration method for a cone-beam CT system,” *Med. Phys.*, vol. 44, no. 5, pp. 1692–1706, May 2017, doi: 10.1002/mp.12163.

[10] G. Li, X. Chen, C. You, X. Huang, Z. Deng, and S. Luo, “A nonconvex model-based combined geometric calibration scheme for micro cone-beam CT with irregular trajectories,” *Med. Phys.*, vol. 50, no. 5, pp. 2759–2774, May 2023, doi: 10.1002/mp.16257.

[11] L. Butzhammer, N. Handke, S. Wittl, G. Herl, and T. Hausotte, “Direct assessment of the influence of pose repeatability on the accuracy of dimensional measurements for computed tomography systems with high degrees of freedom,” *Meas. Sci. Technol.*, vol. 36, no. 2, Feb. 2025, Art. no. 025401, doi: 10.1088/1361-6501/ada05a.

[12] M. Abella, C. Martinez, I. Garcia, P. Moreno, C. De Molina, and M. Desco, “Tolerance to geometrical inaccuracies in CBCT systems: A comprehensive study,” *Med. Phys.*, vol. 48, no. 10, pp. 6007–6019, Oct. 2021, doi: 10.1002/mp.15065.

[13] O. Pivot, S. Voros, C. Chappard, G. Bernard, Y. Grondin, and L. Desbat, “Marker-based C-arm self-calibration with unknown calibration pattern,” *Med. Phys.*, vol. 51, no. 6, pp. 4056–4068, Jun. 2024, doi: 10.1002/mp.17098.

[14] A. Kingston, A. Sakellariou, T. Varslot, G. Myers, and A. Sheppard, “Reliable automatic alignment of tomographic projection data by passive auto-focus,” *Med. Phys.*, vol. 38, no. 9, pp. 4934–4945, Sep. 2011, doi: 10.1118/1.3609096.

[15] Y. Kyriakou, R. M. Lapp, L. Hillebrand, D. Ertel, and W. A. Kalender, “Simultaneous misalignment correction for approximate circular cone-beam computed tomography,” *Phys. Med. Biol.*, vol. 53, no. 22, pp. 6267–6289, Nov. 2008, doi: 10.1088/0031-9155/53/22/001.

[16] J. Shim, W. Kim, H. Lim, and H. Cho, “Self-operating geometry calibration for cone-beam computed tomography using brute-force search,” *IEEE Trans. Nucl. Sci.*, vol. 73, no. 5, pp. 1791–1799, May 2026, doi: 10.1109/TNS.2026.3668928.

[17] D. Panetta, N. Belcari, A. Del Guerra, and S. Moehrs, “An optimization-based method for geometrical calibration in cone-beam CT without dedicated phantoms,” *Phys. Med. Biol.*, vol. 53, no. 14, pp. 3841–3861, Jul. 2008, doi: 10.1088/0031-9155/53/14/009.

[18] S. Luo, L. Zheng, S. Luo, N. Gu, and X. Tang, “Data sustained misalignment correction in microscopic cone beam CT via optimization under the Grangeat epipolar consistency condition,” *Med. Phys.*, vol. 47, no. 2, pp. 498–508, Feb. 2020, doi: 10.1002/mp.13915.

[19] J. Muders and J. Hesser, “Stable and robust geometric self-calibration for cone-beam CT using mutual information,” *IEEE Trans. Nucl. Sci.*, vol. 61, no. 1, pp. 202–217, Feb. 2014, doi: 10.1109/TNS.2013.2293969.

[20] S. Ouadah, J. W. Stayman, G. J. Gang, T. Ehtiati, and J. H. Siewerdsen, “Self-calibration of cone-beam CT geometry using 3D–2D image registration,” *Phys. Med. Biol.*, vol. 61, no. 7, pp. 2613–2632, Apr. 2016, doi: 10.1088/0031-9155/61/7/2613.

[21] B. Tan, J. Cheng, and Q. Yang, “Self-calibration method for spiral CT geometric parameters based on data redundancy conditions,” *Opt. Express*, vol. 33, no. 7, pp. 15964–15974, Apr. 2025, doi: 10.1364/OE.559208.

[22] C. Tönnes and F. G. Zöllner, “Feature-oriented CBCT self-calibration parameter estimator for arbitrary trajectories: FORCAST-EST,” *Appl. Sci.*, vol. 13, no. 16, Aug. 2023, Art. no. 9179, doi: 10.3390/app13169179.

[23] Y. Q. Ma, T. Reynolds, T. Ehtiati, C. Weiss, K. Hong, N. Theodore, et al., “Fully automatic online geometric calibration for non-circular cone-beam CT orbits using fiducials with unknown placement,” *Med. Phys.*, vol. 51, no. 5, pp. 3245–3264, May 2024, doi: 10.1002/mp.17041.

[24] K. Xiao and B. Yan, “Correction of geometric artifact in cone-beam computed tomography through a deep neural network,” *Appl. Opt.*, vol. 60, no. 7, pp. 1843–1850, Mar. 2021, doi: 10.1364/AO.413039.

[25] T. Lin, X. Zhong, L. Chen, X. Ji, Y. Zhang, S. Xie, et al., “ResCA-UNet: Residual coordinate attention enhanced UNet for nonlinear CT geometric calibration,” *Measurement*, vol. 257, Jan. 2026, Art. no. 118671, doi: 10.1016/j.measurement.2025.118671.

[26] L. A. Feldkamp, L. C. Davis, and J. W. Kress, “Practical cone-beam algorithm,” *J. Opt. Soc. Am. A*, vol. 1, no. 6, pp. 612–619, Jun. 1984, doi: 10.1364/JOSAA.1.000612.

[27] N. Hansen and A. Ostermeier, “Completely derandomized self-adaptation in evolution strategies,” *Evol. Comput.*, vol. 9, no. 2, pp. 159–195, Jun. 2001, doi: 10.1162/106365601750190398.